\documentclass[sigplan,screen,authorversion]
{acmart}

\setcopyright{cc}
\setcctype{by}
\acmDOI{10.1145/3871849.3871887}
\acmYear{2027}
\copyrightyear{2027}
\acmISBN{979-8-4007-3146-4/2027/01}
\acmConference[CPP '27]{Proceedings of the 16th ACM SIGPLAN International Conference on Certified Programs and Proofs}{January 11--12, 2027}{Mexico City, Mexico}
\acmBooktitle{Proceedings of the 16th ACM SIGPLAN International Conference on Certified Programs and Proofs (CPP '27), January 11--12, 2027, Mexico City, Mexico}
\acmSubmissionID{poplws27cppmain-p93-p}
\received{2026-09-10}
\received[accepted]{2026-11-10}

\AtBeginDocument{%
  }

\newcommand{\todo}[1]{{\color{red}\textbf{TODO}: #1}}
\newif\iflong        
\longtrue

\usepackage{fontawesome5}
\usepackage{graphicx}
\usepackage{amsthm,mathtools}
\usepackage{stmaryrd}
\usepackage{microtype}
\usepackage{isabelle, isabellesym}
\isabellestyle{it}
\usepackage{mdframed}
\definecolor{shadecolor}{gray}{0.95}

\usepackage[capitalize,noabbrev]{cleveref}
\crefname{def}{Definition}{Definitions}
\crefname{lem}{Lemma}{Lemmas}
\crefname{app}{Appendix}{Appendices}

\usepackage{proof-at-the-end}
\robustify{\path}
\iflong
  \pratendSetGlobal{text link section}
\else
  \pratendSetGlobal{text link={The full proof is given in the extended version of this paper \todo{Add arXiv URL}.}, no proof end}
\fi
\newcommand{\appendixref}[1]{\iflong\cref{#1}\else the extended version of this paper\fi}

\newcommand{\isaCs}[1]{\textsf{\textbf{cs}}\textsubscript{#1}}
\newcommand{\isaYs}[1]{\textsf{\textbf{ys}}\textsubscript{#1}}
\newcommand{\isaZs}[1]{\textsf{\textbf{zs}}\textsubscript{#1}}
\newcommand{\isaY}[1]{\textsf{\textbf{y}}\textsubscript{#1}}
\newcommand{\isaZ}[1]{\textsf{\textbf{z}}\textsubscript{#1}}

\newcommand{\Lmu}{\(\mathsf{L_\mu}\)}
\newcommand{\N}{\mathcal N}
\newcommand{\W}{\mathcal W}
\newcommand{\C}{\mathcal C}
\newcommand{\calP}{\mathcal P}
\newcommand{\ssquare}{{\kern-1pt\raisebox{-1pt}{\rotatebox{45}{${\mathsf{\diamond}}$}}}}
\newcommand{\nosab}{\mathsf{\emptyset}}
\renewcommand{\restriction}{\mathord{\upharpoonright}}
\newcommand{\ddl}{\llbracket}
\newcommand{\ddr}{\rrbracket}

\newcommand{\shp}{\dagger}
\newcommand{\comp}[1]{#1^\text{c}}
\newcommand{\sabocomp}[1]{#1^\text{C}}
\newcommand{\sabodual}[1]{#1^\text{D}}

\newcommand{\dL}{\(\mathsf{dL}\)}
\newcommand{\dGL}{\(\mathsf{dGL}\)}
\newcommand{\GLs}{\(\mathsf{GL_s}\)}
\newcommand{\RGL}{\(\mathsf{RGL}\)}
\newcommand{\GL}{\(\mathsf{GL}\)}
\newcommand{\FLC}{\(\mathsf{FLC}\)}
\newcommand{\rlGL}{\(\mathsf{rlGL}\)}
\newcommand{\DRec}{\raisebox{\depth}{\rotatebox{180}{\textbf{r}}}}
\newcommand{\DTest}{\raisebox{\depth}{\rotatebox{180}{\text{?}}}}
\newcommand{\Test}{\text{?}}
\newcommand{\Rec}{\textbf{r}}
\newcommand{\Dual}[1]{{#1}^{\text{d}}}
\newcommand{\args}[1]{\mathit{args}_{#1}}

\newcommand{\FRgm}[1]{#1^{\dagger}}
\newcommand{\FRfml}[1]{#1^{\sharp}}
\newcommand{\RGLtoFLC}[1]{#1^{\flat}}
\newcommand{\rltoLmu}[1]{#1^{\reflectbox{$\flat$}}}
\newcommand{\GLstorl}[2]{#2^{#1}}

\newcommand{\itersub}{\mathsf{iter{\_}sub}}
\newcommand{\nested}{\mathsf{nested}}

\DeclareMathOperator{\Sup}{Sup}
\DeclareMathOperator{\Inf}{Inf}
\DeclareMathOperator{\dom}{dom}
\DeclareMathOperator{\Lfp}{LFP}
\DeclareMathOperator{\Gfp}{GFP}
\DeclareMathOperator{\supp}{Supp}
\DeclareMathOperator{\enc}{Enc}
\newcommand{\lfpmath}{\(\Lfp\)}

\newcommand{\noah}[1]{\textcolor{red}{Noah: #1}}

\newtheorem*{theorem*}{Theorem}
\begin{document}

\title{Formalizing Game and Fixpoint Logics: Translations and a Generalized Bekic Principle}

\author{Jun Xu}
\authornote{Corresponding author.}
\orcid{0009-0008-0727-8044}
\affiliation{%
  \institution{Chinese University of Hong Kong}
  \city{Hong Kong}
  \country{Hong Kong}
}
\email{jun.xu@link.cuhk.edu.hk}

\author{Noah Abou El Wafa}
\orcid{0000-0002-3987-9919}
\affiliation{%
  \institution{Karlsruhe Institute of Technology}
  \city{Karlsruhe}
  \country{Germany}
}
\email{noah.abouelwafa@kit.edu}

\author{Marvin Brieger}
\orcid{0000-0001-9656-2830}
\affiliation{%
  \institution{Karlsruhe Institute of Technology}
  \city{Karlsruhe}
  \country{Germany}
}
\email{brieger@kit.edu}

\begin{abstract}
This article presents a formalization of game logic with sabotage (\GLs{}) and a family of modal fixpoint logics in Isabelle/HOL. 
On top of this,
a chain of semantics-preserving translations is formalized,
which confirms correctness of the subtle embedding of \GLs{} into the modal $\mu$-calculus via a translation involving a multiple-exponential blowup in size.
The formal proof reveals delicate details and technicalities in the proofs that go beyond the original and confirms the correctness for the subtle fixpoint translations.
For these translations, we prove a novel generalization of Beki\v{c}'s theorem,
which provides an explicit
expression for mutual recursion over arbitrarily many variables.
Along the way, we provide a reusable extension of the Isabelle algebra library for finite product lattices.
\end{abstract}



\maketitle

\section{Introduction} 
\label{sec:intro}
\begin{figure}[h]
  \centering
 \includegraphics[width=0.7\linewidth]{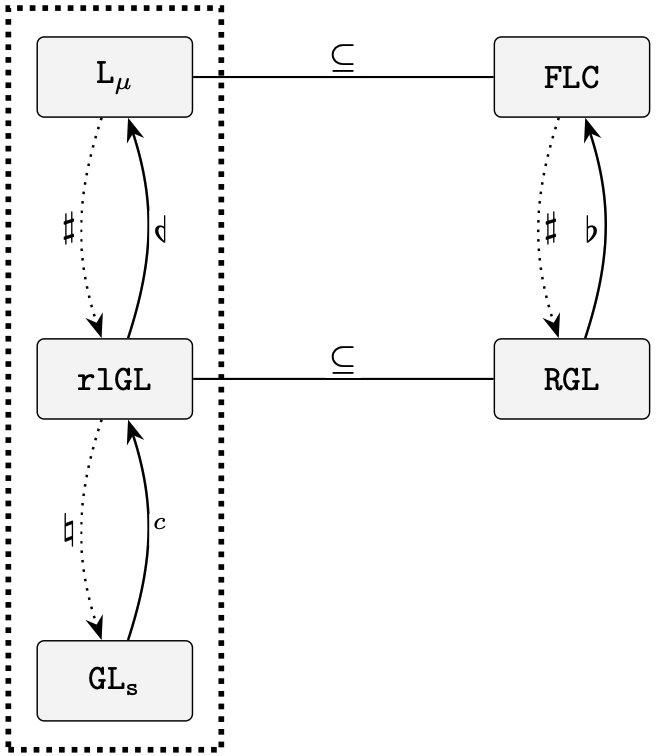}
  \caption{\GLs{} translates to \Lmu{} via right-linear Game Logic (\rlGL{}). \Lmu{} and \rlGL{} are subsets of Fixpoint Logic with Chop (\FLC{}) and Recursive Game Logic (\RGL{}) respectively.}
  \label{fig:translations}
  \Description{Translation framework for the logics.}
\end{figure}

Game Logic (\GL{}) was introduced by Parikh to reason about two-player games \cite{Parikh1983}. 
It is strictly less expressive than the modal $\mu$-calculus (\Lmu{}) \cite{Berwanger2005}. 
Game Logic with Sabotage (\GLs{}) \cite{Abou_El_Wafa_2024} extends \GL{} with \textit{sabotage contexts} and was shown to match \Lmu{} in expressive power. 
Since \Lmu{} \cite{Kozen1983} is a standard specification language with mature verification tools, a translation from \GLs{} to \Lmu{} would transfer these tools to games.
In the \GLs{} paper \cite{Abou_El_Wafa_2024}, a system of translations is established, 
as illustrated in \cref{fig:translations}.

However, the translations in \cref{fig:translations} are complex, relying on a family of translations for many logics. 
Such translations have historically been error-prone.
For example, 
a previous completeness proof for \GL{} \cite{enqvist2019} based on translation to \Lmu{} relied on a completeness result for \Lmu{} \cite{Afshari2017},
but the result for \Lmu{} was later shown false \cite{kloibhofer2023}.
On the other hand, the translation from \GLs{} to \Lmu{} \cite{Abou_El_Wafa_2024} is substantially more intricate than that of \cite{enqvist2019} because of sabotage contexts.
This motivates formalizing this translation to ensure correctness.
Another reason to formalize \GLs{} is that it uses neighborhood semantics, which have only been formalized once \cite{dGLpaper,Differential_Game_Logic-AFP}.

The most complex translation in the \GLs{} paper \cite{Abou_El_Wafa_2024} is the one from \GLs{} to \rlGL{}. 
It is challenging to formalize because the mathematical translation contains formulas that are proven to exist but have no explicit form.
These in turn rely on a generalized form of the Beki\v{c} Theorem (\cite{Abou_El_Wafa_2024}, Theorem 5.9) that converts a vectorial fixpoint over a product lattice into simple scalar fixpoints.

Beki\v{c} theorem is used in places such as term rewriting systems \cite{DiazCaro2015}, model checking \cite{Anderson1994}, and more recently analysis of probabilistic programs \cite{Wang2024}.
Here is the binary form:
\begin{theorem}[Beki\v{c}, binary version]
  \label{thm:bekic_binary}
     Let $E,F$ be complete lattices, and let $f: E\times F \rightarrow E\times F$ be a monotone function. Then
    \begin{equation}
      \label{eqn:Bekic_binary}
      \mu \begin{bmatrix}
        x_1 \\ x_2
    \end{bmatrix}. \begin{bmatrix}
        f_1(x_1,x_2) \\
        f_2(x_1,x_2)
    \end{bmatrix} = \begin{bmatrix}
        \mu x_1. f_1(x_1,\mu x_2.f_2(x_1,x_2)) \\
        \mu x_2. f_2(\mu x_1.f_1(x_1,x_2),x_2)
    \end{bmatrix}.
    \end{equation}
\end{theorem}

Unfortunately the above theorem is not handy for translation,
and it would be beneficial if $\GLstorl{c}{(\cdot)}$ receives a generalization of \cref{thm:bekic_binary} to $n$-ary products with an appropriate per-coordinate expression for the $n$-ary fixpoint.
One might contend that one could derive such an expression by iterating \cref{thm:bekic_binary}.
Each step of the iterative process applies \cref{thm:bekic_binary} to a $k$-ary operator,
to yield a scalar coordinate plus a $(k-1)$-ary fixpoint,
starting with the $n$-ary operator.
This eliminates fixpoint variables one by one.
While this works for any concrete number,
$n$ is arbitrary and this will yield a chain of reductions for $n,n-1,\dots$.
One prior work describes an algorithm in this spirit (\cite{Wang2024}, Algorithm 1),
but to prove properties about the output,
it would be convenient to have an inductive invariant that describes the system after any $k$ steps,
rather than dealing with a monolithic reduction procedure.
Unfortunately, we have not found in literature an inductive variant suitable for our purpose.

We tackle this problem by providing an explicit formula (\cref{def:nested}) that witnesses the generalization of \cref{thm:bekic_binary}.
We are able to prove this generalization (\cref{thm:general_bekic}) in one induction without referencing \cref{thm:bekic_binary}.
This gives us an explicit formal expression for $\GLstorl{c}{(\cdot)}$ with the proper semantic property (\cref{thm:syn_Bekic}).
We are then able to confirm the soundness of the  \GLs{}-to-\rlGL{} translation.
Along the way, our formalization uncovers subtle details and technicalities beyond the original paper.
The result works not only for our translation but in any setting where a simultaneous fixpoint needs to be unfolded.

The individual contributions of this paper are as follows:
\begin{itemize}
  \item The syntax and semantics of \GLs{} and a family of fixpoint logics are formalized.
  \item Soundness of the translation from \GLs{} into \Lmu{} is formalized,
  including all translations represented by the solid arrows in \cref{fig:translations}.
  \item The formalization adds formal details beyond the original proofs.
  \item We give a concrete formulation and formalized proof of a generalized Beki\v{c} Theorem.
  \item We extend the Isabelle library HOL-Algebra with finite product lattices and lattice isomorphisms.
\end{itemize}

\textit{Organization of the paper.}
\footnote[1]{The supplementary material contains Isabelle code. 
To access definitions/lemmas/theorems in this paper, search for the associated names (those with \texttt{typewriter} font) directly in Isabelle jedit.
} 
\cref{sec:prelim} recalls our logics and discusses formalized syntax.
\cref{sec:formal_fun_lat_fp} discusses formalized lattices and fixpoints.
\cref{sec:trans_RGL_FLC} translates between \RGL{} and Fixpoint Logic with Chop (\FLC{}) and discusses normal forms and substitution.
\cref{sub:semantics} introduces formalized semantics.
\cref{sec:trans_rlGL_Lmu} translates between \rlGL{} and \Lmu{}.
\cref{sec:trans_GLs_rlGL} translates from \GLs{} to \rlGL{}, explaining technical issues including fresh variable generation and iterated substitution.
\cref{sec:Bekic} introduces the general Beki\v{c} Theorem.
\cref{sec:discussion} discusses related work.
\cref{sec:conc} concludes.

\section{Game and Fixpoint Logics}
\label{sec:prelim}
In addition to recalling our logics,
we discuss issues in formalized syntax such as inductive predicates and substitution.
Inductive predicates can precisely define intuitive math definition of logical fragments,
and substitution is conventionally a heavy part of syntax engineering.

\subsection{Syntax}
\label{sub:syntaxes}
The syntax of \GLs{}, \RGL{}, and \FLC{} is formalized as deep embedding with datatypes.

\begin{definition}[\path{GLs_game}, \path{GLs_fml}]
  \label[def]{GLs}
  The syntax of \GLs{} \cite[Sec.~3.1]{Abou_El_Wafa_2024} is defined recursively for games $g$ and formulas $f$:
  \begin{align*}
    & g \coloneq a~|~{\sim} a~|~\Dual{g}~|~\Test{f}~|~\DTest{f}~|~g_1\cup g_2~|~g_1\cap g_2~|~g_1; g_2~|~g^*~|~g^\times \\
    & f \coloneq P~|~\neg f~|~f_1\vee f_2~|~f_1\wedge f_2~|~\langle g\rangle f
  \end{align*}
\end{definition}
A game is played between two players, Angel and Demon. 
We point the reader to \cite[Sec.~3.1]{Abou_El_Wafa_2024} for the meanings of these constructs.

\paragraph{On Demonic Connectives}
One could express Demonic connectives $\cap, \DTest{(\cdot)}, (\cdot)^\times$ using Angelic connectives and $\Dual{g}$, 
so there is choice to implement them as derived operators or to add them to the \texttt{datatype}.
We keep Demonic connectives as constructors because translations pattern-match on them.

\begin{definition}[\path{RGL_game}, \path{RGL_fml}]
  \label[def]{RGL}
  The syntax of \RGL{} \cite[Sec.~3.1]{Abou_El_Wafa_2024} is defined recursively for games $g$ and formulas $f$:
  \begin{align*}
    & g \coloneq a~|~\Dual{g}~|~x~|~\Test{f}~|~\DTest{f}~|~g_1\cup g_2~|~g_1\cap g_2~|~g_1; g_2~|~\Rec{x}. g~|~\DRec{x}. g  \\
    & f \coloneq P~|~\neg f~|~f_1\vee f_2~|~f_1\wedge f_2~|~\langle g\rangle f
  \end{align*}
\end{definition}

The rule of $\Rec{x}.g$ is as follows.
First play $g$.
When~$x$ is seen, start an instance of $g$ in its place. 
When the instance is finished, resume play after the occurrence of $x$.

Right-linear Game Logic (\rlGL{}) serves as an intermediate logic for the translations from \GLs{} to \Lmu{}.
It is defined as follows \cite[Sec.~5.2]{Abou_El_Wafa_2024}.

\begin{definition}[\path{rl_gm}, \path{rl_fml}]
  \label[def]{rlGL}
  An \RGL{} game $g$ is \textit{right-linear in}~$x$ if it does not contain a subgame of the form $g_1;g_2$ where~$x$ is free in $g_1$. 
  An \RGL{} game is \textit{right-linear} if every subgame of the form $\Rec{x}. g$ and $\DRec{x}.g$ satisfies that $g$ is right-linear in $x$.
\end{definition}

Next, we turn to the fixpoint logics \FLC{} \cite{MuellerOlm1999} and \Lmu{} \cite{Kozen1983}.

\begin{definition}[\path{FLC_fml},\path{Lmu}]
  \label[def]{def:FLC_Lmu_syn}
  The syntax of FLC is defined recursively for formulas $f$:
\begin{align*}
  f \coloneq P~ & |~\neg f~|~x~|~Id~|~f_1\vee f_2~|~f_1\wedge f_2~|~f_1 \circ f_2~\\
  & |~\langle a\rangle f~|~[a]f~|~\mu x.f~|~\nu x.f
\end{align*}

  The syntax of \Lmu{} is defined recursively for formulas $f$:
\begin{align*}
  f \coloneq P~ & |~\neg P~|~x~|~Id~|~f_1\vee f_2~|~f_1\wedge f_2~\\
  & |~\langle a\rangle f~|~[a]f~|~\mu x.f~|~\nu x.f
\end{align*}
\end{definition}

Notice that \Lmu{} only allows negation on atomic formula. 
This does not affect expressiveness, as any formula is equivalent to its \textit{normal form} by a normalization procedure.
We discuss normal forms in \cref{sub:inductive_fragment}.

\subsection{Implementation of Syntax}
In this section, we explain our approach to the implementations of inductive fragments of our logics and substitution.
\subsubsection{Inductive Fragments}
\label{sub:inductive_fragment}
These are needed when intuitive math definitions are not explicit enough for formalization.
For example, induction over \rlGL{} formulas requires an explicit induction rule for the \rlGL{} fragment.
We implement \rlGL{} along with other inductive fragments using Isabelle's \textbf{inductive} predicates.
In particular, we discuss normal forms,
\rlGL{} and left-closedness.
\paragraph{Normal Forms}
\label{sub:normal}
Normal form is intuitively the result of pushing $\Dual{(\cdot)}$ down the AST of a game,
as well as pushing $\neg (\cdot)$ down the AST of a formula,
using De Morgan's Law.
It is defined \cite[Sec.~3.3.3]{Abou_El_Wafa_2024} informally as

\begin{definition}[\path{RGL_nodual_fml}]
  \label[def]{def:nml}
 An \RGL{} game is in \textit{normal form} if the dual operator $\Dual{(\cdot)}$ does not occur over variables, whereas a formula is in normal form if negation $\neg$ is only applied to atomic formulas.
\end{definition}

Semantic operators can fail to be monotone if the expression is not normal.
For instance, 
in $\ddl\Rec x. \Dual{x}\ddr = \mu q. \Dual{q}$ (see \cref{def:RGL_sem}), 
if $q_1 \leq q_2$ as functions, 
then $q_1(\comp{A}) \leq q_2(\comp{A})$ then $\Dual{q_1}(A) \geq \Dual{q_2}(A)$, 
destroying monotonicity.
Disallowing $x$ under an odd number of $\Dual{(\cdot)}$ operators avoids this.

Here is a code excerpt for normal form.
For example,
case \isa{DVar} allows for variables $y\neq x$ to satisfy nodual with respect to $x$.
Case \isa{Rec} lets the predicate go through recursion homomorphically.
Our predicate refines \cref{def:nml} to a precise inductively defined fragment with explicit rules.

\begin{isabelle}%
\isacommand{inductive}\isamarkupfalse%
\ RGL{\isacharunderscore}nodual{\isacharunderscore}game{\isacharcolon}{\isacharcolon}\ {\isachardoublequoteopen}RGL{\isacharunderscore}game\ {\isasymRightarrow}\ bool{\isachardoublequoteclose}\isanewline
\ \ \isakeyword{and}\isamarkupfalse%
\ RGL{\isacharunderscore}nodual{\isacharunderscore}fml\ {\isacharcolon}{\isacharcolon}\ {\isachardoublequoteopen}RGL{\isacharunderscore}fml\ {\isasymRightarrow}\ bool{\isachardoublequoteclose}\ \isakeyword{where}\isamarkupfalse%
{\isasymdots}\isanewline
\ \ {\isacharbar}\ RGL{\isacharunderscore}gm{\isacharunderscore}nodual{\isacharunderscore}Var{\isacharcolon}\ {\isachardoublequoteopen}{\isacharparenleft}RGL{\isacharunderscore}gm{\isacharunderscore}nodual\ x{\isacharparenright}\ {\isacharparenleft}RGL{\isacharunderscore}Var\ y{\isacharparenright}{\isachardoublequoteclose}\isanewline
\ \ {\isacharbar}\ RGL{\isacharunderscore}gm{\isacharunderscore}nodual{\isacharunderscore}DVar{\isacharcolon}\ {\isachardoublequoteopen}x\ {\isasymnoteq}\ y\ {\isasymLongrightarrow}\ RGL{\isacharunderscore}gm{\isacharunderscore}nodual\ x\ {\isacharparenleft}RGL{\isacharunderscore}Dual\ {\isacharparenleft}RGL{\isacharunderscore}Var\ y{\isacharparenright}{\isacharparenright}{\isachardoublequoteclose}\isanewline
\ \ {\isacharbar}\ RGL{\isacharunderscore}gm{\isacharunderscore}nodual{\isacharunderscore}Rec{\isacharcolon}\ {\isachardoublequoteopen}RGL{\isacharunderscore}gm{\isacharunderscore}nodual\ x\ g\ {\isasymLongrightarrow}\ RGL{\isacharunderscore}gm{\isacharunderscore}nodual\ x\ {\isacharparenleft}RGL{\isacharunderscore}Rec\ y\ g{\isacharparenright}{\isachardoublequoteclose}%
\end{isabelle}%

\paragraph{Right-linearity and Left-Closedness}
Recall that \rlGL{} relies on the predicate ``right-linearity in \textit{x}'', which is parametric in \textit{x}.
Our work has two occasions where a stronger predicate independent of \textit{x} is used (\Cref{lem:rltoFlcEqRgltoFlcConst_original,sub:iter_sub_trans}).
In both cases,
we need to express that a formula is right-linear in every \textit{x}.
Here is a snippet for both \texttt{rl\_gm\_in x} and \texttt{RGL\_gm\_left\_closed}:
\begin{isabelle}%
\isacommand{inductive}\isamarkupfalse%
\ RGL{\isacharunderscore}gm{\isacharunderscore}left{\isacharunderscore}closed{\isacharcolon}{\isacharcolon}\ {\isachardoublequoteopen}RGL{\isacharunderscore}game\ {\isasymRightarrow}\ bool{\isachardoublequoteclose}\isanewline
\ \ \ \ \isakeyword{and}\isamarkupfalse%
\ RGL{\isacharunderscore}fml{\isacharunderscore}left{\isacharunderscore}closed{\isacharcolon}{\isacharcolon}\ {\isachardoublequoteopen}RGL{\isacharunderscore}fml\ {\isasymRightarrow}\ bool{\isachardoublequoteclose}\ \isakeyword{where}\isamarkupfalse%
\ \ {\isasymdots}\isanewline
\ \ {\isacharbar}\ left{\isacharunderscore}closed{\isacharunderscore}seq{\isacharcolon}\ {\isachardoublequoteopen}RGL{\isacharunderscore}game{\isacharunderscore}closed\ g{\isadigit{1}}\ {\isasymLongrightarrow}\ RGL{\isacharunderscore}gm{\isacharunderscore}left{\isacharunderscore}closed\ g{\isadigit{1}}\ {\isasymLongrightarrow}\ RGL{\isacharunderscore}gm{\isacharunderscore}left{\isacharunderscore}closed\ g{\isadigit{2}}\ {\isasymLongrightarrow}\ RGL{\isacharunderscore}gm{\isacharunderscore}left{\isacharunderscore}closed\ {\isacharparenleft}g{\isadigit{1}}\ {\isacharsemicolon}{\isacharsemicolon}\ g{\isadigit{2}}{\isacharparenright}{\isachardoublequoteclose}%
\isanewline
\isacommand{inductive}\isamarkupfalse%
\ rl{\isacharunderscore}gm{\isacharunderscore}in\ {\isacharcolon}{\isacharcolon}\ {\isachardoublequoteopen}ident\ {\isasymRightarrow}\ RGL{\isacharunderscore}game\ {\isasymRightarrow}\ bool{\isachardoublequoteclose}\isanewline
\ \ \isakeyword{and}\isamarkupfalse%
\ rl{\isacharunderscore}fml{\isacharunderscore}in\ {\isacharcolon}{\isacharcolon}\ {\isachardoublequoteopen}ident\ {\isasymRightarrow}\ RGL{\isacharunderscore}fml\ {\isasymRightarrow}\ bool{\isachardoublequoteclose}\ \isakeyword{for}\ x\ \isakeyword{where}{\isasymdots}\isamarkupfalse%
\isanewline
{\isacharbar}\ rl{\isacharunderscore}gm{\isacharunderscore}in{\isacharunderscore}seq\ {\isacharcolon}\ {\isachardoublequoteopen}x\ {\isasymnotin}\ free{\isacharunderscore}var{\isacharunderscore}game\ g{\isadigit{1}}\ {\isasymLongrightarrow}\ rl{\isacharunderscore}gm{\isacharunderscore}in\ x\ g{\isadigit{2}}\ {\isasymLongrightarrow}\ rl{\isacharunderscore}gm{\isacharunderscore}in\ x\ {\isacharparenleft}g{\isadigit{1}}\ {\isacharsemicolon}{\isacharsemicolon}\ g{\isadigit{2}}{\isacharparenright}{\isachardoublequoteclose}%
\end{isabelle}%
The principal difference between the two predicates above is that \textit{RGL-gm-left-closed (g1 ;; g2)} requires $g1$ to be closed
but \textit{rl-gm-in x (g1 ;; g2)} requires $x$ not free in $g1$.
When proofs require formulas to be right-linear in all $x$, 
\textit{RGL-gm-left-closed} is easier to work with because it does not need a universal quantifier to express the condition,
at the expense of being an over-approximation.

Our inductive predicates give precise formulations of intuitive concepts and also make induction easy.

\subsubsection{Substitution}
\label{sub:subst_intro}
We have implemented two substitution routines,
one for \FLC{} (used in \cref{def:RGLtoFLC}) and the other for \RGL{} (used in \cref{def:GLstorlGL}).
The more general routine is based on partial maps,
and is implemented for \RGL{}.
The implementation is necessary because \RGL{} has a mechanism for generating an unbounded number of variables (\cref{sub:fresh_var_gen}),
so a substitution needs to have a record for variable lookup.
That record is implemented as partial map.
We show a snippet for illustration of this idea:
\begin{isabelle}%
\isacommand{type{\isacharunderscore}synonym}\isamarkupfalse%
\ subst\ {\isacharequal}\ {\isachardoublequoteopen}ident\ {\isasymrightharpoonup}\ RGL{\isacharunderscore}game{\isachardoublequoteclose}%
\isanewline
\isacommand{fun}\isamarkupfalse%
\ subst{\isacharunderscore}gm{\isacharcolon}{\isacharcolon}\ {\isachardoublequoteopen}subst\ {\isasymRightarrow}\ {\isacharparenleft}RGL{\isacharunderscore}game\ {\isasymRightarrow}\ RGL{\isacharunderscore}game{\isacharparenright}{\isachardoublequoteclose}\isanewline
\isakeyword{and}\isamarkupfalse%
\ subst{\isacharunderscore}fml{\isacharcolon}{\isacharcolon}\ {\isachardoublequoteopen}subst\ {\isasymRightarrow}\ {\isacharparenleft}RGL{\isacharunderscore}fml\ {\isasymRightarrow}\ RGL{\isacharunderscore}fml{\isacharparenright}{\isachardoublequoteclose}\isanewline
\ \ \isakeyword{where}\isamarkupfalse%
\isanewline
\ \ {\isachardoublequoteopen}subst{\isacharunderscore}gm\ {\isasymsigma}\ {\isacharparenleft}RGL{\isacharunderscore}Var\ x{\isacharparenright}\ {\isacharequal}\isanewline
\ \ \ \ {\isacharparenleft}\isakeyword{case}\ {\isasymsigma}\ x\ \isakeyword{of}\ None\ {\isasymRightarrow}\ RGL{\isacharunderscore}Var\ x\isanewline
\ \ \ \ \ \ \ \ \ \ \ \ \ \ \ {\isacharbar}\ Some\ g\ {\isasymRightarrow}\ g{\isacharparenright}{\isachardoublequoteclose}\isanewline
{\isacharbar}\ {\isachardoublequoteopen}subst{\isacharunderscore}gm\ {\isasymsigma}\ {\isacharparenleft}RGL{\isacharunderscore}Atm{\isacharunderscore}Game\ a{\isacharparenright}\ {\isacharequal}\ {\isacharparenleft}RGL{\isacharunderscore}Atm{\isacharunderscore}Game\ a{\isacharparenright}{\isachardoublequoteclose}\isanewline
{\isacharbar}\ {\isasymdots}\isanewline
{\isacharbar}\ {\isachardoublequoteopen}subst{\isacharunderscore}gm\ {\isasymsigma}\ {\isacharparenleft}f\ {\isasyminter}{\isasyminter}\ g{\isacharparenright}\ {\isacharequal}\ {\isacharparenleft}{\isacharparenleft}subst{\isacharunderscore}gm\ {\isasymsigma}\ f{\isacharparenright}\ {\isasyminter}{\isasyminter}\ {\isacharparenleft}subst{\isacharunderscore}gm\ {\isasymsigma}\ g{\isacharparenright}{\isacharparenright}{\isachardoublequoteclose}\isanewline
{\isacharbar}\ {\isachardoublequoteopen}subst{\isacharunderscore}gm\ {\isasymsigma}\ {\isacharparenleft}\textsf{\textbf{r}}\ x{\isachardot}\ g{\isacharparenright}\ {\isacharequal}\ {\isacharparenleft}\textsf{\textbf{r}}\ x\ {\isachardot}\ {\isacharparenleft}subst{\isacharunderscore}gm\ {\isacharparenleft}{\isasymsigma}{\isacharparenleft}x\ {\isacharcolon}{\isacharequal}\ None{\isacharparenright}{\isacharparenright}\ g{\isacharparenright}{\isacharparenright}{\isachardoublequoteclose}%
\end{isabelle}%
This method is inspired by \cite{dGLpaper,Differential_Game_Logic-AFP}.
The substitution (\texttt{subst\_gm}) keeps a set of key-value pairs (the $\sigma$) and serves a lookup table when any free variable is encountered.
It can substitute an unlimited number of variables.

By contrast, the substitution for \FLC{} only works for distinguished variables $u$ and $v$, represented as \textit{Ju, Vee}:

\begin{isabelle}%
\isacommand{fun}\isamarkupfalse%
\ FLC{\isacharunderscore}subst\ {\isacharcolon}{\isacharcolon}{\isachardoublequoteopen}FLC{\isacharunderscore}fml\ {\isasymRightarrow}\ FLC{\isacharunderscore}fml\ {\isasymRightarrow}\ FLC{\isacharunderscore}fml{\isachardoublequoteclose}\ \isakeyword{where}\isamarkupfalse%
\isanewline
\ \ {\isasymdots}\isanewline
{\isacharbar}\ {\isachardoublequoteopen}FLC{\isacharunderscore}subst\ {\isasympsi}\ {\isacharparenleft}FLC{\isacharunderscore}Var\ x{\isacharparenright}\ {\isacharequal}\ {\isacharparenleft}\isakeyword{if}\ x\ {\isacharequal}\ Ju\ {\isasymor}\ x\ {\isacharequal}\ Vee\ \isakeyword{then}\ {\isasympsi}\ \isakeyword{else}\ FLC{\isacharunderscore}Var\ x{\isacharparenright}{\isachardoublequoteclose}%
\isanewline
{\isacharbar}\ {\isachardoublequoteopen}FLC{\isacharunderscore}subst\ {\isasympsi}\ {\isacharparenleft}FLC{\isacharunderscore}mu\ x\ {\isasymphi}{\isacharparenright}\ {\isacharequal}\ FLC{\isacharunderscore}mu\ x\ {\isacharparenleft}FLC{\isacharunderscore}subst\ {\isasympsi}\ {\isasymphi}{\isacharparenright}{\isachardoublequoteclose}
\end{isabelle}%

This is obviously less general than \textit{subst-gm} as \textit{Ju} and \textit{Vee} are defined as natural numbers 1 and 2 respectively.
However, one trade-off is that proofs for syntactic invariants become easier,
partly because \textit{FLC-subst} goes through binders homomorphically,
unlike \textit{subst-gm} which modifies $\sigma$ at $\Rec x.g$.
Invariants of \textit{subst-gm} cost twice the number of lines as those of \textit{FLC-subst} because they serve a complicated client function (\cref{def:iter_sub}).

\section{Formalized Functions, Lattices and Fixpoints}
\label{sec:formal_fun_lat_fp}
This section introduces our formalization of functions,
lattices and fixpoints
and is independent of the logics.
In particular, we discuss how to build a product lattice library and a lattice isomorphism library.
The ideas are transferable to the general setting of products and isomorphisms, 
so they may be useful for anyone formalizing mathematics involving products and isomorphisms.
Readers interested only in the logics can skip this section.

\paragraph{Definitions and Notations}
We recall the necessary definitions for lattices and fixpoints.
A \textit{complete lattice} is a partially-ordered set where each subset has $\Sup{}$ and $\Inf{}$. 
A function $f:L\rightarrow K$ is monotone if~$a \leq_L b \implies f(a) \leq_K f(b)$.
A \textit{fixpoint} of a monotone function~$f:L\rightarrow L$ is an element $x\in L$ such that $f(x)=x$. 
The \textit{least fixpoint} (LFP) of $f$ is denoted by $\mu f$.
The \textit{greatest fixpoint} (GFP) of $f$ is denoted by $\nu f$.
The Knaster-Tarski theorem states that a monotone function $f:L\rightarrow L$ on a complete lattice $L$ always has an LFP and a GFP.

For a set $S$, let $\calP (S)$ denote the powerset of $S$, which is a complete lattice by inclusion.
We denote the set of monotone functions from $\calP (S)$ to $\calP (S)$ by $\mathcal W(S)$ (\path{op_of}).
Note that $\W(S)$ is a complete lattice with point-wise order.
For a monotone $f$ from~$\calP (S)$ to $\calP (S)$, the \textit{dual} function $\Dual{f}:\calP (S)\rightarrow \calP (S)$ is given by $\Dual{f}(A) = \comp{f(\comp{A})}$.

\subsection{Implementation of Basic Functions}
The functions used in \cite{Abou_El_Wafa_2024}, such as effectivity functions, are defined on specific sets,
whereas Isabelle functions are total on their type.
We explain how we bridge this gap.

\paragraph{Functions with Restricted Domains}
\label{para:impl_funcset}
An Isabelle function is total and has type \texttt{f::'a->'b}, which means it is defined for any value of type \texttt{'a}.
We restrict its domain using \texttt{HOL-Library.FuncSet}:

\begin{isabelle}%
\isacommand{definition}\isamarkupfalse%
\ Pi\ {\isacharcolon}{\isacharcolon}\ {\isachardoublequoteopen}{\isacharprime}a\ set\ {\isasymRightarrow}\ {\isacharparenleft}{\isacharprime}a\ {\isasymRightarrow}\ {\isacharprime}b\ set{\isacharparenright}\ {\isasymRightarrow}\ {\isacharparenleft}{\isacharprime}a\ {\isasymRightarrow}\ {\isacharprime}b{\isacharparenright}\ set{\isachardoublequoteclose}\isanewline
\ \ \isakeyword{where}\isamarkupfalse%
\ {\isachardoublequoteopen}Pi\ A\ B\ {\isacharequal}\ {\isacharbraceleft}f{\isachardot}\ {\isasymforall}x{\isachardot}\ x\ {\isasymin}\ A\ {\isasymlongrightarrow}\ f\ x\ {\isasymin}\ B\ x{\isacharbraceright}{\isachardoublequoteclose}%
\isanewline
\isacommand{definition}\isamarkupfalse%
\ extensional\ {\isacharcolon}{\isacharcolon}\ {\isachardoublequoteopen}{\isacharprime}a\ set\ {\isasymRightarrow}\ {\isacharparenleft}{\isacharprime}a\ {\isasymRightarrow}\ {\isacharprime}b{\isacharparenright}\ set{\isachardoublequoteclose}\isanewline
\ \ \isakeyword{where}\isamarkupfalse%
\ {\isachardoublequoteopen}extensional\ A\ {\isacharequal}\ {\isacharbraceleft}f{\isachardot}\ {\isasymforall}x{\isachardot}\ x\ {\isasymnotin}\ A\ {\isasymlongrightarrow}\ f\ x\ {\isacharequal}\ undefined{\isacharbraceright}{\isachardoublequoteclose}%
\end{isabelle}%

This work only uses the case where $B$ is a constant family, so $Pi$ reduces to the usual domain and range restrictions.
For this we use the infix notation \isa{A\ {\isasymrightarrow}\ B}, which denotes the set of functions mapping $A$ into $B$.

\paragraph{Effectivity Functions}
Effectivity functions \cite{enqvist2019,Abou_El_Wafa_2024} are monotone functions from $\calP(A)$ to $\calP(A)$ for a set of states~$A$, i.e., the elements of $\W(A)$.
They are implemented as follows.

\begin{isabelle}%
\ {\isachardoublequoteopen}carrier{\isacharunderscore}of\ A\ {\isacharequal}\ {\isacharparenleft}Pow\ A\ {\isasymrightarrow}\ Pow\ A{\isacharparenright}\ {\isasyminter}\ extensional\ {\isacharparenleft}Pow\ A{\isacharparenright}{\isachardoublequoteclose}%
\isanewline
\ {\isachardoublequoteopen}mono{\isacharunderscore}of\ A\ {\isacharequal}\ {\isacharbraceleft}f{\isachardot}\ {\isasymforall}x\ y{\isachardot}\ x\ {\isasymsubseteq}\ A\ {\isasymand}\ y\ {\isasymsubseteq}\ A\ {\isasymand}\ x\ {\isasymsubseteq}\ y\ {\isasymlongrightarrow}\ f\ x\ {\isasymsubseteq}\ f\ y{\isacharbraceright}{\isachardoublequoteclose}%
\isanewline
\ {\isachardoublequoteopen}effective{\isacharunderscore}fn{\isacharunderscore}of\ A\ {\isacharequal}\ carrier{\isacharunderscore}of\ A\ {\isasyminter}\ mono{\isacharunderscore}of\ A{\isachardoublequoteclose}%
\end{isabelle}%

The implementation is parametrized over a set \isa{A}.
We instantiate \isa{A} with the state space of a \textit{neighborhood structure} (defined in \cref{sub:semantics}).

\paragraph{Equality of Effectivity Functions}
The following criterion for equality between effectivity functions is used throughout our formalization:

\begin{isabelle}%
\isacommand{lemma}\isamarkupfalse%
\ eff{\isacharunderscore}fn{\isacharunderscore}eq{\isacharcolon}
\ \ {\isachardoublequoteopen}f\ {\isasymin}\ effective{\isacharunderscore}fn{\isacharunderscore}of\ w\ {\isasymLongrightarrow}\ g\ {\isasymin}\ effective{\isacharunderscore}fn{\isacharunderscore}of\ w\ {\isasymLongrightarrow}\ {\isacharparenleft}{\isasymAnd}s{\isachardot}\ s\ {\isasymin}\ Pow\ w\ {\isasymLongrightarrow}\ f\ s\ {\isacharequal}\ g\ s{\isacharparenright}\ {\isasymLongrightarrow}\ f\ {\isacharequal}\ g{\isachardoublequoteclose}%
\end{isabelle}%

Since effectivity functions are \texttt{undefined} outside of \isa{Pow\ w},
the lemma reduces an equality of effectivity functions to the equalities \isa{f\ s\ {\isacharequal}\ g\ s} for all subsets \isa{s} of \isa{w},
saving the need for a separate check of the values outside of the domain.

\subsection{Implementation of Concrete Fixpoints}
We directly use formulas from Knaster-Tarski theorem to implement fixpoints in $\W(S)$ and $\calP(S)$:
\begin{isabelle}%
\isacommand{definition}\isamarkupfalse%
\ Lfp{\isacharunderscore}family\ {\isacharcolon}{\isacharcolon}\ {\isachardoublequoteopen}{\isacharprime}a\ set\ {\isasymRightarrow}\ {\isacharparenleft}{\isacharparenleft}{\isacharprime}a\ set\ {\isasymRightarrow}\ {\isacharprime}a\ set{\isacharparenright}\ {\isasymRightarrow}\ {\isacharparenleft}{\isacharprime}a\ set\ {\isasymRightarrow}\ {\isacharprime}a\ set{\isacharparenright}{\isacharparenright}\ {\isasymRightarrow}\ {\isacharparenleft}{\isacharprime}a\ set\ {\isasymRightarrow}\ {\isacharprime}a\ set{\isacharparenright}\ set{\isachardoublequoteclose}\ \isakeyword{where}\isamarkupfalse%
\isanewline
\ \ {\isachardoublequoteopen}Lfp{\isacharunderscore}family\ A\ f\ {\isacharequal}\ {\isacharbraceleft}{\isasymphi}{\isachardot}\ {\isasymphi}\ {\isasymin}\ effective{\isacharunderscore}fn{\isacharunderscore}of\ A\ {\isasymand}\ fun{\isacharunderscore}le\ {\isacharparenleft}f\ {\isasymphi}{\isacharparenright}\ {\isasymphi}{\isacharbraceright}{\isachardoublequoteclose}%
\isanewline
\isacommand{definition}\isamarkupfalse%
\ Lfp\ {\isacharcolon}{\isacharcolon}\ {\isachardoublequoteopen}{\isacharprime}a\ set\ {\isasymRightarrow}\ {\isacharparenleft}{\isacharparenleft}{\isacharprime}a\ set\ {\isasymRightarrow}\ {\isacharprime}a\ set{\isacharparenright}\ {\isasymRightarrow}\ {\isacharparenleft}{\isacharprime}a\ set\ {\isasymRightarrow}\ {\isacharprime}a\ set{\isacharparenright}{\isacharparenright}\ {\isasymRightarrow}\ {\isacharparenleft}{\isacharprime}a\ set\ {\isasymRightarrow}\ {\isacharprime}a\ set{\isacharparenright}{\isachardoublequoteclose}\ \isakeyword{where}\isamarkupfalse%
\isanewline
\ \ {\isachardoublequoteopen}Lfp\ w\ F\ a\ {\isacharequal}\ {\isacharparenleft}\isakeyword{if}\ a\ {\isasymsubseteq}\ w\ \isakeyword{then}\ ambient{\isacharunderscore}inter\ w\ {\isacharbraceleft}{\isasymphi}\ a\ {\isacharbar}\ {\isasymphi}{\isachardot}\ {\isasymphi}\ {\isasymin}\ Lfp{\isacharunderscore}family\ w\ F{\isacharbraceright}\ \isakeyword{else}\ undefined{\isacharparenright}{\isachardoublequoteclose}%
\isanewline
\isacommand{definition}\isamarkupfalse%
\ sLfp{\isacharunderscore}family{\isacharcolon}{\isacharcolon}\ {\isachardoublequoteopen}{\isacharprime}a\ set\ {\isasymRightarrow}\ {\isacharparenleft}{\isacharprime}a\ set\ {\isasymRightarrow}\ {\isacharprime}a\ set{\isacharparenright}\ {\isasymRightarrow}\ {\isacharprime}a\ set\ set{\isachardoublequoteclose}\ \isakeyword{where}\isamarkupfalse%
\isanewline
\ \ {\isachardoublequoteopen}sLfp{\isacharunderscore}family\ A\ F\ {\isacharequal}\ {\isacharbraceleft}B\ {\isasymin}\ Pow\ A{\isachardot}\ F\ B\ {\isasymsubseteq}\ B{\isacharbraceright}{\isachardoublequoteclose}%
\isanewline
\isacommand{definition}\isamarkupfalse%
\ sLfp{\isacharcolon}{\isacharcolon}\ {\isachardoublequoteopen}{\isacharprime}a\ set\ {\isasymRightarrow}\ {\isacharparenleft}{\isacharprime}a\ set\ {\isasymRightarrow}\ {\isacharprime}a\ set{\isacharparenright}\ {\isasymRightarrow}\ {\isacharprime}a\ set{\isachardoublequoteclose}\ \isakeyword{where}\isamarkupfalse%
\isanewline
\ \ {\isachardoublequoteopen}sLfp\ w\ F\ {\isacharequal}\ ambient{\isacharunderscore}inter\ w\ {\isacharparenleft}sLfp{\isacharunderscore}family\ w\ F{\isacharparenright}{\isachardoublequoteclose}%
\end{isabelle}%

This definition allows to define $\N\ddl \Rec x. g\ddr^I$, for example.
A similar construction is used for $\calP(|\N|)$.

\paragraph{Fixpoints from Function Lattice to Set Lattice}
We have a subtle equality between \lfpmath{} in $\calP(S)$ and $\W(S)$, named \texttt{Lfp\_to\_sLfp}.
Intuitively, under some restriction specified below,
fixpoints over function lattice can be computed pointwise.

\begin{lemma}[{\cite[Lemma~2.2]{Abou_El_Wafa_2024}}]
  \label[lem]{lem:lfptoslfp}
If $F:\W(S)\rightarrow \W(S)$ is monotone and 
$F(u)(A) = F(c_{u(A)})(A)$ for all $u\in \W(S)$ and $A\subseteq X$ then $(\mu u. F(u))(A) = \mu B. (F(c_B)(A))$
where $c_B$ is constant function at $B$.
\end{lemma}

The above lemma is applied in key places of our formalization. 
In semantics of \RGL{} (\cref{def:RGL_sem}),
recursive games are interpreted as a fixpoint in $\W(S)$.
\cref{lem:lfptoslfp} reduces this fixpoint to $\calP(S)$ in \cref{sub:lfp_fun_set},
proving soundness of the translation from \rlGL{} to \Lmu{}.
Note that despite its use in semantics,
\cref{lem:lfptoslfp} applies to any complete lattice.

\subsection{Abstract and Product Lattices}
\label{sub:prod_lattice}
We introduce a new product lattice library for our implementation of \cref{thm:general_bekic}.
There are prior implementations of product lattices:
one implementation \cite{Mueller99} uses the Isabelle typeclass \textit{pcpo} (Pointed Complete Partial Order),
and finite vectors are available as a typeclass in the HOL-Analysis library \cite{isabelle_finite_cartesian_product}.
Our work is custom built on top of \texttt{HOL-Algebra} for better integration with the library.

Isabelle \textbf{locale}s can be viewed as modules.
\texttt{HOL-Algebra} provides a \path{complete_lattice} locale, which can be instantiated by exhibiting a partially-ordered set with $\Sup$ and $\Inf$ for every subset of the \texttt{carrier} set parameter.
After instantiation, we have lemmas for a complete lattice, for example Knaster-Tarski (\path{Knaster_Tarski}).
We use this locale to organize our semantic domains $\W(S)$ and $\calP(S)$.
We extend this locale to the $n$-fold product lattice.

\paragraph{Implementation of Product Lattices}
We implement the underlying set of a product lattice (\path{cart_prod_carrier}) as

\begin{isabelle}%
\isacommand{definition}\isamarkupfalse%
\ car{\isacharunderscore}prod{\isacharunderscore}carrier{\isacharcolon}{\isacharcolon}\ {\isachardoublequoteopen}{\isacharprime}a\ gorder\ list\ {\isasymRightarrow}\ {\isacharparenleft}nat\ {\isasymRightarrow}\ {\isacharprime}a{\isacharparenright}\ set{\isachardoublequoteclose}\ \isakeyword{where}\isamarkupfalse%
\isanewline
\ \ {\isachardoublequoteopen}car{\isacharunderscore}prod{\isacharunderscore}carrier\ Ls\ {\isacharequal}\ {\isacharbraceleft}f\ {\isasymin}\ {\isacharbraceleft}{\isadigit{1}}{\isachardot}{\isachardot}length\ Ls{\isacharbraceright}\ {\isasymrightarrow}\isactrlsub E\ lattice{\isacharunderscore}union\ Ls{\isachardot}\isanewline
\ \ \ \ {\isasymforall}i{\isasymin}{\isacharbraceleft}{\isadigit{1}}{\isachardot}{\isachardot}length\ Ls{\isacharbraceright}{\isachardot}\ f\ i\ {\isasymin}\ get{\isacharunderscore}carrier\ Ls\ i{\isacharbraceright}{\isachardoublequoteclose}%
\end{isabelle}%

We equip the product with a pointwise order (\path{cart_prod}).

The use case of the above structures is the following. 
First we define an abstract locale (\path{cart_prod_lattice})
\begin{isabelle}
\isakeywordONE{locale}\isamarkupfalse%
\ cart{\isacharunderscore}{\kern0pt}prod{\isacharunderscore}{\kern0pt}lattice\ {\isacharequal}{\kern0pt}\ \isanewline
\ \ \isakeywordTWO{fixes}\ Ls{\isacharcolon}{\kern0pt}{\isacharcolon}{\kern0pt}{\isachardoublequoteopen}{\isacharprime}{\kern0pt}a\ gorder\ list{\isachardoublequoteclose}\isanewline
\ \ \isakeywordTWO{assumes}\ Ls{\isacharunderscore}{\kern0pt}len{\isacharunderscore}{\kern0pt}pos{\isacharcolon}{\kern0pt}\ {\isachardoublequoteopen}length\ Ls\ {\isachargreater}{\kern0pt}\ {\isadigit{0}}{\isachardoublequoteclose}\isanewline
\ \ \ \ \isakeywordTWO{and}\ Ls{\isacharunderscore}{\kern0pt}comp{\isacharunderscore}{\kern0pt}lat{\isacharcolon}{\kern0pt}\ {\isachardoublequoteopen}{\isasymAnd}i{\isachardot}{\kern0pt}\ i{\isasymin}{\isacharbraceleft}{\kern0pt}{\isadigit{1}}{\isachardot}{\kern0pt}{\isachardot}{\kern0pt}length\ Ls{\isacharbraceright}{\kern0pt}\ {\isasymLongrightarrow}\ complete{\isacharunderscore}{\kern0pt}lattice\ {\isacharparenleft}{\kern0pt}Ls\ {\isasymsqdot}\ i{\isacharparenright}{\kern0pt}{\isachardoublequoteclose}
\end{isabelle}
which takes in a \textit{'a gorder list} and assumes that each member of the list is a complete lattice.
We prove that whenever we instantiate a \textit{cart-prod-lattice} locale with parameter \textit{Ls},
the ordered set \isa{{\isasymOtimes}Ls} is a complete lattice.
In Isabelle this is expressed by the \textbf{sublocale} relation
\begin{isabelle}
    \isakeywordONE{sublocale}\isamarkupfalse%
\ cart{\isacharunderscore}{\kern0pt}prod{\isacharunderscore}{\kern0pt}lattice\ {\isasymsubseteq}\ complete{\isacharunderscore}{\kern0pt}lattice\ {\isachardoublequoteopen}{\isasymOtimes}Ls{\isachardoublequoteclose}
\end{isabelle}
A sublocale relation $L1\subseteq L2$ enables all results of $L2$ in an $L1$ instantiation.

\paragraph{Implementation of Lattice Isomorphisms}
Additionally, we provide a locale for complete lattice isomorphisms (\path{complete_lattice_hom}).

\begin{isabelle}
    \isakeywordONE{locale}\isamarkupfalse%
\ complete{\isacharunderscore}{\kern0pt}lattice{\isacharunderscore}{\kern0pt}hom\ {\isacharequal}{\kern0pt}\isanewline
\ \ E{\isacharcolon}{\kern0pt}\ complete{\isacharunderscore}{\kern0pt}lattice\ E\ {\isacharplus}{\kern0pt}\ F{\isacharcolon}{\kern0pt}\ complete{\isacharunderscore}{\kern0pt}lattice\ F\ \isakeywordTWO{for}\ E\ {\isacharparenleft}{\kern0pt}\isakeywordTWO{structure}{\isacharparenright}{\kern0pt}\ \isakeywordTWO{and}\ F\ {\isacharparenleft}{\kern0pt}\isakeywordTWO{structure}{\isacharparenright}{\kern0pt}\isanewline
{\isacharplus}{\kern0pt}\ \isakeywordTWO{fixes}\ {\isasymphi}\ \isakeywordTWO{and}\ {\isasympsi}\ \isakeywordTWO{and}\ TE\ \isakeywordTWO{and}\ TF\isanewline
\isakeywordTWO{assumes}\ funcset{\isacharunderscore}{\kern0pt}forward{\isacharcolon}{\kern0pt}\ {\isachardoublequoteopen}{\isasymphi}{\isasymin}\ carrier\ E\ {\isasymrightarrow}\isactrlsub E\ carrier\ F{\isachardoublequoteclose}\isanewline
\isakeywordTWO{and}\ opE{\isacharcolon}{\kern0pt}\ {\isachardoublequoteopen}TE\ {\isasymin}\ carrier\ E\ {\isasymrightarrow}\isactrlsub E\ carrier\ E{\isachardoublequoteclose}\isanewline
\isakeywordTWO{and}\ hom{\isacharunderscore}{\kern0pt}le{\isacharunderscore}{\kern0pt}forward{\isacharcolon}{\kern0pt}\ {\isachardoublequoteopen}{\isasymAnd}x\ y{\isachardot}{\kern0pt}\ x{\isasymin}\ carrier\ E\ {\isasymLongrightarrow}\ y{\isasymin}\ carrier\ E\ {\isasymLongrightarrow}\ x\ {\isasymsqsubseteq}\isactrlbsub E\isactrlesub \ y\ {\isasymLongrightarrow}\ {\isasymphi}\ x\ {\isasymsqsubseteq}\isactrlbsub F\isactrlesub \ {\isasymphi}\ y{\isachardoublequoteclose}\isanewline
\isakeywordTWO{and}\ left{\isacharunderscore}{\kern0pt}inv{\isacharcolon}{\kern0pt}\ {\isachardoublequoteopen}{\isasymAnd}x{\isachardot}{\kern0pt}\ x{\isasymin}\ carrier\ E\ {\isasymLongrightarrow}\ {\isasympsi}\ {\isacharparenleft}{\kern0pt}{\isasymphi}\ x{\isacharparenright}{\kern0pt}\ {\isacharequal}{\kern0pt}\ x{\isachardoublequoteclose}\isanewline
\isakeywordTWO{and}\ comm{\isacharcolon}{\kern0pt}\ {\isachardoublequoteopen}{\isasymAnd}x{\isachardot}{\kern0pt}\ x{\isasymin}carrier\ E\ {\isasymLongrightarrow}\ {\isacharparenleft}{\kern0pt}{\isasymphi}\ {\isasymcirc}\ TE{\isacharparenright}{\kern0pt}\ x\ {\isacharequal}{\kern0pt}\ {\isacharparenleft}{\kern0pt}TF\ {\isasymcirc}\ {\isasymphi}{\isacharparenright}{\kern0pt}\ x{\isachardoublequoteclose}
\isanewline
\isakeywordTWO{and}\dots
\end{isabelle}
The locale takes two parameter lattices $E,F$, a pair of maps $\varphi, \psi$ between them, and self-maps $TE,TF$.
It assumes the maps satisfy compatibility and monotone conditions.
Within the locale compatibility results for $\Lfp$ is proven, for example $\varphi(\Lfp TE) = \Lfp TF$.
It is convenient for formally exhibiting $\Lfp$ or $\Gfp$ of lattices.
We have used it to prove the arity 1 case of \cref{thm:general_bekic}.

\section{Semantics}
\label{sub:semantics}
This section is about the implementation of neighborhood semantics.
All proofs of soundness rely on the semantics introduced here.
Formalization of semantics requires datatype choices for neighborhood structures (\cref{def:nbd_struct}) and for valuations,
which in turn depends on the formal fixpoint theory of \cref{sec:formal_fun_lat_fp}, 
developed independently from this section.

\paragraph{Basic Semantic Ingredients}
\textit{Neighborhood structure} is our first semantic ingredient.
\paragraph{Comparison with Kripke Semantics}
Neighborhood semantics is strictly more general than Kripke semantics.
For example, consider the formula $\square \varphi \wedge \square \psi \rightarrow \square (\varphi \wedge \psi)$.
This is valid in every Kripke frame, i.e. every transition leads to both $\varphi$ and $\psi$.
In neighborhood semantics modality is interpreted as application of function instead:
$s\in \langle g\rangle\varphi$ means $s\in \ddl g\ddr(\ddl f\ddr)$.
Intuitively this corresponds to Angel having a strategy to play $g$ from $s$ into a state of $f$,
and evidently distributivity is no longer a tautology,
as Angel does not have control over \textit{which} state of $f$ she can play into.

Neighborhood semantics is a record in Isabelle defined as follows.

\begin{definition}[\path{Nbd_Struct}]
  A \textit{neighborhood structure} is a record $\mathcal N$ with the following data:
  \label[def]{def:nbd_struct}
  \begin{enumerate}
    \item A set of states $|\mathcal N|$, a set of atomic games $\mathbb G$ and a set of atomic propositions $\mathbb P$
    \item An interpretation for propositions $\mathcal N: \mathbb P \rightarrow \calP (|\mathcal N|)$, assigning propositions the satisfying subset of states.
    \item An interpretation for games $\mathcal N: \mathbb G \rightarrow \mathcal W(|\mathcal N|)$.
  \end{enumerate}
  For an intuitive explanation, refer to \cite{Abou_El_Wafa_2024}.
\end{definition}

Let $\mathbb V$ be the set of variables.
A \textit{valuation} is a function $I:~\mathbb V \rightarrow~\W(|\N|)$.
Let $I[x\mapsto w]$ denote the valuation that agrees with $I$ everywhere except that it sends $x$ to $w$.
We implement valuations as total maps.
In principle one could also use partial maps with the standard \texttt{option} type.
The disadvantage of partial maps is that we need to check in every semantic lemma for the correct domain of a valuation and use \texttt{THE} to extract values when there is one,
which makes proof engineering cumbersome.

To ensure a valuation has the correct codomain, we impose a formal criterion:

\begin{isabelle}%
\isacommand{definition}\isamarkupfalse%
\ is{\isacharunderscore}val\ {\isacharcolon}{\isacharcolon}\ {\isachardoublequoteopen}{\isacharprime}a\ Nbd{\isacharunderscore}Struct\ {\isasymRightarrow}\ {\isacharprime}a\ val\ {\isasymRightarrow}\ bool{\isachardoublequoteclose}\ \isakeyword{where}\isamarkupfalse%
\isanewline
\ \ {\isachardoublequoteopen}is{\isacharunderscore}val\ N\ I\ {\isasymequiv}\ {\isasymforall}i{\isachardot}\ I\ i\ {\isasymin}\ effective{\isacharunderscore}fn{\isacharunderscore}of\ {\isacharparenleft}World\ N{\isacharparenright}{\isachardoublequoteclose}%
\end{isabelle}%

This criterion follows us in every proof involving a valuation.
A prior formalization of differential game logic (\dGL{}) \cite{dGLpaper,Differential_Game_Logic-AFP} lifts this criterion using \texttt{typedef} and does the checking at type level,
which has some notational advantage.
We could adopt this in future work.

The final semantic ingredient is \textit{sabotage context}, which is a function $c:\mathbb G\rightarrow \{\nosab, \diamond, \ssquare\}$.
It is a record of which player has sabotaged which atomic game.
$c(a)=\nosab$ means $a$ is not sabotaged yet, $c(a)=\diamond$ means Angel has sabotaged $a$, and $c(a)=\ssquare$ means Demon has sabotaged $a$.
A context on $a$ impacts how \textit{future} plays of $a$ are enacted, as explained in \cite{Abou_El_Wafa_2024}.
We implement $\{\nosab, \diamond, \ssquare\}$ using \texttt{datatype}
which makes case distinction easier than using \texttt{set}.

Let $c_a^\diamond$ denote the context that agrees with $c$ everywhere other than sending $a$ to $\diamond$.
Let $\C$ be the set of all contexts (\path{ALL_CX}). 
Let $A\subseteq |N|\times \C$. 
The sabotage complement $\sabocomp{A}$ is given by~$\{(w,c):(w,\bar c)\notin A\}$ (\path{sabo_comp}).
Let $w\in \W(|N|\times \C)$. 
The sabotage dual $\sabodual{w}$ is given by $\sabodual{w}(A) = \sabocomp{w(\sabocomp{A})}$ (\path{sabo_dual}). 
We refer readers to \cite{Abou_El_Wafa_2024} for a detailed explanation of these concepts.

With these building blocks we interpret our logics. 
For \RGL{}, we follow \cite[Sec.~3.3.2]{Abou_El_Wafa_2024}.
We highlight the important cases necessary to understand our formalizations
and refer the reader to the original source.
Note that \rlGL{} $\subseteq$ \RGL{} inherits the semantics from \RGL{}.

\begin{definition}[\path{RGL_game_sem}, \path{RGL_fml_sem}]
  \label[def]{def:RGL_sem}
      Let $\N$ be a neighborhood structure and $I$ be a valuation.
      The semantics of \RGL{} is given mutually recursively as follows.
      Formulas are interpreted into $\calP (|\N|)$ and
      \begin{align*}
        & \N\ddl \langle\alpha\rangle\phi\ddr^I = \N\ddl\alpha\ddr^I(\N\ddl\phi\ddr^I)\span
      \end{align*} 
    Games are interpreted into $\W(|\N|)$ and
    \begin{align*}
      & \N\ddl x \ddr^I = I(x) 
      && \N\ddl\alpha;\beta\ddr^I=\N\ddl \alpha\ddr^I\circ \N\ddl\beta\ddr^I \\
      & \N\ddl \Rec x. g\ddr^I=\mu q.\N\ddl g\ddr^{I[x\mapsto q]}
    \end{align*}
\end{definition}

The semantics of FLC \cite{MuellerOlm1999} uses exactly the same infrastructure as \RGL{}. 
\Lmu{} inherits the semantics of \FLC{}.
We omit its semantics and refer the reader to the Isabelle definition \texttt{FLC\_sem}.

For the semantics of \GLs{}, 
we also highlight a few important cases and
leave the rest to \cite[Def.~3.1]{Abou_El_Wafa_2024}.
\begin{definition}[\path{GLs_game_sem}, \path{GLs_fml_sem}]
     Let $\N$ be a monotone neighborhood structure. 
     The semantics of a \GLs{} formula  is an element of $\calP  (|\N|\times \C)$.
     The semantics of a \GLs{} game is a monotone function in $\W(|\N|\times \C)$. 
     They are given mutually recursively as follows. 
     For formulas,
      \begin{align*}
        & \N\ddl P\ddr_s = \N(P)\times \C
        & \N\ddl \langle\alpha\rangle\phi\ddr_s = \N\ddl\alpha\ddr_s(\N\ddl\alpha\ddr_s)
        && 
      \end{align*}
      and for games,
      \begin{align*}
        & \N\ddl {\sim} a\ddr_s(A)= A^\diamond_a
        && \N\ddl\Dual{g}\ddr_s=\sabodual{\N\ddl g\ddr_s} \\
        & \mathrlap{\N\ddl g^*\ddr_s(A)=\mu B.A\cup \N\ddl \alpha\ddr_s(B)}
    \end{align*}
\end{definition}

\section{Formalized Translations between \texorpdfstring{\RGL{}}{} and \texorpdfstring{\FLC{}}{}}
\label{sec:trans_RGL_FLC}
In this section we discuss translations between \RGL{} and \FLC{} \cite[Sec.~5.1]{Abou_El_Wafa_2024}.
The translations have two syntactic subtleties: they are only defined on normal forms (\cref{def:RGLtoFLC}) and they rely on capture-avoiding substitution.

We present the relevant cases below.

\subsection{Definition of Translations}
\label{sub:trans_RGL_FLC}

\begin{definition}[\path{RGL_gm2Flc}, \path{RGL_fml2Flc}]
\label[def]{def:RGLtoFLC}
The function $\RGLtoFLC{(\cdot)}$ translates from \RGL{} to \FLC{}.
Let $u$ and $v$ be fresh variables.
For \RGL{} formulas,
\begin{align*}
    & \RGLtoFLC{P} = P 
    & & 
    \RGLtoFLC{\neg P } = \neg P \\
    & \RGLtoFLC{(\langle\alpha\rangle\phi)} = \RGLtoFLC{\alpha}[\RGLtoFLC{\phi}/u,v]
    & & \dots 
\end{align*}
    For \RGL{} games,
    \begin{align*}
    & \RGLtoFLC{a} =\langle a\rangle u 
    & & \RGLtoFLC{x} = x\circ v \\
    & \RGLtoFLC{(\alpha;\beta)}=\RGLtoFLC{\alpha}[\RGLtoFLC{\beta}/u,v] 
    && \RGLtoFLC{(\Rec x. g)}=(\mu x.(\RGLtoFLC{g}[Id/u,v]))\circ u
\end{align*}
\end{definition}

\begin{definition}[\path{Flc2Rgl}, \path{Flc2Rgl_fml}]
\label[def]{def:FLCtoRGL}
  An FLC formula $\varphi$ is translated into an \RGL{} game $\FRgm{\varphi}$ \cite[Sec.~5.1.1]{Abou_El_Wafa_2024}, recursively on $\varphi$ as
  \begin{align*}
  & P^{\shp}=\Test P;\DTest\bot 
  && (\neg P)^\shp = \Test\neg P; \DTest\bot \\
  & (\mu x. \phi)^\shp=\Rec x. \phi^\shp 
  & & \dots
  \end{align*}
  An FLC formula $\varphi$ is translated to $\FRfml{\varphi}\coloneq~\langle\FRgm{\varphi}\rangle\bot$.
  We refer to \cite{Abou_El_Wafa_2024} for intuition.
\end{definition}

Note that general negation and duals are missing from \cref{def:FLCtoRGL} and \cref{def:RGLtoFLC}.
This is because the translations are defined only on normal forms (\cref{sub:normal}).

\subsection{Implementation of Translations}
\label{sub:syn_criteria}
The translations are implemented as straightforward recursive functions (\textbf{fun}) in Isabelle.

\paragraph{On Substitution}
In \cref{def:RGLtoFLC} the notation $\varphi[\psi/u,v]$ means simultaneously substituting occurrences of $u$ and $v$ in $\varphi$ by $\psi$.
It is customary to define capture-avoiding substitutions (or what we call \textit{admissible} substitutions), which in our code is a standard recursive \texttt{FLC\_subst\_adm}.

This criterion, along with a suite of utility lemmas consisting of \({\sim}\)600 LoC, formalizes the admissibility condition in \cite{Abou_El_Wafa_2024}:
``$u$ does not appear in $\varphi$ in a context where a free variable of $\psi$ is bound in $\varphi$''. 
This showcases the significant proof engineering needed to make such informal conditions precise.

For translation purpose, we have a very general admissibility lemma \texttt{Rgl2Flc\_adm}, stated informally in \cite{Abou_El_Wafa_2024}.
The notation \textit{{\isasymlbrakk}.{\isasymrbrakk}} is Isabelle idiom grouping multiple assumptions.
\begin{isabelle}%
\isacommand{lemma}\isamarkupfalse%
\ Rgl{\isadigit{2}}Flc{\isacharunderscore}adm{\isacharcolon}
\ \ {\isachardoublequoteopen}{\isasymlbrakk}RGL{\isacharunderscore}nodual{\isacharunderscore}game\ g{\isacharsemicolon}\ RGL{\isacharunderscore}gm{\isacharunderscore}no{\isacharunderscore}uv\ g{\isasymrbrakk}\ {\isasymLongrightarrow}\ FLC{\isacharunderscore}subst{\isacharunderscore}adm\ {\isacharparenleft}Rgl{\isacharunderscore}gm{\isadigit{2}}Flc\ g{\isacharparenright}\ {\isacharbraceleft}{\isacharbraceright}\ u\ f{\isadigit{1}}\ {\isasymand}\ FLC{\isacharunderscore}subst{\isacharunderscore}adm\ {\isacharparenleft}Rgl{\isacharunderscore}gm{\isadigit{2}}Flc\ g{\isacharparenright}\ {\isacharbraceleft}{\isacharbraceright}\ v\ f{\isadigit{1}}{\isachardoublequoteclose}%
\end{isabelle}

The above lemma says any substitution into translated \RGL{} expressions that do not contain $u,v$ free is admissible.
Interestingly, different cases of $g$ follow different routes to admissibility.
For $\Rec x. g$ admissibility follows because $u,v$ are substituted by $Id$ in translation,
so no substitution ever occurs.
For $g_1;g_2$ however, translation substitutes $u,v$ by $\RGLtoFLC{g_2}$ in $g_1$ and our proof goes into details of \textit{composite} substitutions.
This showcases the nuances involved in formalizing math statements.

\paragraph{Syntactic Substitution Corresponds to Semantic Valuation}
When interpreting a formula $\varphi$ with a
valuation $I[x\mapsto \psi]$ that sends free variable $x$ to some $\psi$,
it is sometimes possible to substitute syntactically $x$ by $\psi$ in $\varphi$,
and interpret the substituted expression with valuation $I$.
The relation is stated as follows.

\begin{lemma}[\path{FLC_subst_sem_compat}]
  \label[lem]{lem:D2}
  Let $\varphi$ be an \FLC{} formula.
  If the substitution $\varphi[\psi/x]$ is admissible, then we have
  $\N\ddl \varphi[\psi/x]\ddr^I =~\N\ddl \varphi\ddr^{I[x\mapsto \N\llbracket \psi\rrbracket^I]}$.
\end{lemma}

There is a similar statement for \RGL{} (\cite[Lemma.~D.1]{Abou_El_Wafa_2024}, also \texttt{syntax\_semantics\_subst\_compat}) which we omit.
In that lemma, the substitution for \RGL{} is the more general lookup-based routine,
as is introduced in \cref{sub:subst_intro}.

\subsection{Soundness}
\label{sub:soundness_RGL_FLC}
Based on results we developed in the previous sections, we prove the soundness lemma for translation from \RGL{} to \FLC{}:

\begin{theorem}[\path{Rgl2Flc_sound}]
\label{lem:RGL2FLC_sound}
Let~$\N$ be a neighborhood structure and $I$ be a valuation. 
Let $g$ be a normal \RGL{} game and $f$ a normal \RGL{} formula. 
Suppose~$g$ and $f$ do not contain $u,v$ as free variables. Let $w\in \W(|\N|)$ and $A\subseteq |\N|$. 
We have

\begin{align*}
    & \N\ddl f \ddr^I = \N\ddl \RGLtoFLC{f}\ddr^I(A) \\
    & \N\ddl g \ddr^I \circ w = \N\ddl \RGLtoFLC{g}\ddr^{I[u,v\mapsto w]}.
\end{align*}
Hence $\N \models f$ iff $\N\models \RGLtoFLC{f}$.
\end{theorem}

In particular, 
since the $\langle \alpha\rangle \phi$ and $\Rec x. g$ cases use substitution, 
we employ \cref{lem:D2} for the case $\varphi=\RGLtoFLC{g}$.
For the admissibility condition required for \cref{lem:D2}, we employ \textit{Rgl2Flc-adm}.

\begin{proof}[Proof sketch of \Cref{lem:RGL2FLC_sound}]
  By mutual induction over normal $g$ and $f$ with arbitrary $I$. 
  For $g_1;g_2$, $\langle g\rangle f$, $\Rec{x}.g$, $\DRec{x}.g$ cases, use \path{FLC_subst_sem_compat} to push substitution into $I$ to invoke Induction Hypothesis on $I[x\mapsto \cdot]$.
\end{proof}

We notice equality between effectivity functions needs to be established many times in the proof.
We extensively use the lemma \isa{eff-fn-eq} introduced in \cref{sub:semantics} for this, 
so that equality for two effectivity functions $f,g$ can be checked
only on inputs $s\in \calP(|\N|)$:

\begin{isabelle}%
\isacommand{show}\isamarkupfalse%
\ {\isachardoublequoteopen}{\isacharquery}LHS\ {\isacharequal}\ {\isacharquery}RHS{\isachardoublequoteclose}\ \isacommand{apply}\isamarkupfalse%
\ {\isacharparenleft}rule\ eff{\isacharunderscore}fn{\isacharunderscore}eq{\isacharbrackleft}OF\ b{\isadigit{1}}\ b{\isadigit{2}}{\isacharbrackright}{\isacharparenright}\isanewline
\isacommand{proof}\isamarkupfalse%
\ {\isacharminus}\ \isacommand{fix}\isamarkupfalse%
\ s\ \isacommand{assume}\isamarkupfalse%
\ {\isachardoublequoteopen}s\ {\isasymin}\ Pow\ {\isacharparenleft}World\ N{\isacharparenright}{\isachardoublequoteclose}%
\isanewline\isasymdots\isanewline
\ {\isachardoublequoteopen}{\isacommand{show}}\ {\isacharquery}LHS\ s\ {\isacharequal}\ {\isacharquery}RHS\ s{\isachardoublequoteclose}\ \isacommand{using}\isamarkupfalse%
\ \isasymdots\ \isacommand{by}\isamarkupfalse%
\ auto%
\end{isabelle}%

In this proof pattern, \textit{b1} and \textit{b2} discharge the proof obligation that both sides are effectivity functions.
We no longer have to go through a case distinction whether $s\in \calP(w)$, 
as required by Isabelle's default rule \textit{(rule ext)}.
The notational advantage stacks up when the number of cases grows large,
easing the proof engineering process.

We remark that soundness of translation from \FLC{} to \RGL{} (\cref{def:FLCtoRGL}) is easily proved (\path{Flc2Rgl_sound}) with a standard induction on normal forms with arbitrary valuation.

\section{Formalized Translations between \texorpdfstring{\rlGL{}}{} and \texorpdfstring{\Lmu{}}{}}
\label{sec:trans_rlGL_Lmu}
The translation from \Lmu{} to \rlGL{} is inherited from the translation $\FRgm{(\cdot)}$ and soundness is inherited too,
thanks to our implementation of \Lmu{} as a subset.
We focus our discussion on the translation from \rlGL{} to \Lmu{}.

\subsection{Definition of Translation from \texorpdfstring{\rlGL{}}{} to \texorpdfstring{\Lmu{}}{}}
Although \rlGL{} is a subset of RGL, translation is only partially inherited, as illustrated below.

\begin{definition}[\path{rl_gm2Flc}]
  An \rlGL{} formula is translated into an \FLC{} formula \cite[Sec.~5.2]{Abou_El_Wafa_2024} via $\rltoLmu{(\cdot)}$ recursively as follows. 
  The translations agree with $\RGLtoFLC{(\cdot)}$ except in the following cases:
  \begin{align*}
   & \rltoLmu{x} = x 
   && \rltoLmu{(\alpha ; \beta)} = \rltoLmu{\alpha}[\rltoLmu{\beta}/u] \\
   & \rltoLmu{(\Rec x. g)} = \mu x. \rltoLmu{g}
   && \rltoLmu{(\DRec x. g)} = \nu x. \rltoLmu{g} \\
   & \rltoLmu{(\langle\alpha\rangle\phi)} = \rltoLmu{\alpha}[\rltoLmu{\phi}/u]
   && \dots
\end{align*}
\end{definition}

The basic strategy to prove soundness of $\rltoLmu{(\cdot)}$ is to show it agrees with $\RGLtoFLC{(\cdot)}$ in most cases.
Here is the statement.

\begin{theorem}[{\cite[Prop.~5.4]{Abou_El_Wafa_2024}} also \path{rl2Flc_Rgl2Flc_eq}]
  \label{lem:rl2Flc_eq}
  For $\varphi$ a closed, well-named \rlGL{} formula,
  $\N\ddl\rltoLmu{\varphi}\ddr^I = \N\ddl\RGLtoFLC{\varphi}\ddr^I$.
\end{theorem}

There are three steps in the $\Rec x. g$ case (and analogously the $\DRec x. g$ case) in the proof of \cref{lem:rl2Flc_eq}, 
that are routine on paper (Appendix D.3 in \cite{Abou_El_Wafa_2024}), but which require significant extra proof engineering in a formal proof:
relating fixpoints in $\W(S)$ to fixpoints in $\calP(S)$ (\cref{sub:lfp_fun_set}),
keeping track of the valuation of $v$ (\cref{sub:mod_val}),
and a generalization to closed formulas (\cref{sub:closed}).
We discuss each in turn.

\subsubsection{Reducing Fixpoints from Function Lattice to Set Lattice}
\label{sub:lfp_fun_set}
We use \cref{lem:lfptoslfp} for the case where $F$ is interpretation operator.
Let $g$ be a \rlGL{} game and consider proving the recursion case
$\N\ddl \Rec x. \rltoLmu{g}\ddr^I(A) = \mu q. \ddl \rltoLmu{g}\ddr^{I[x\mapsto q]}(A)$ for \cref{lem:rl2Flc_eq}.
It can be proven (\cite[Appendices~C.1 and C.2]{abouelwafa2024long}) that $F(q)=\ddl \rltoLmu{g}\ddr^{I[x\mapsto q]}$ satisfies \cref{lem:lfptoslfp} if $g$ is right-linear in every variable.
Intuitively such games can have the goal set $A$ absorbed into the interpretation.
We have $\mu q. \ddl \rltoLmu{g}\ddr^{I[x\mapsto q]}(A)= \mu B. (\ddl \rltoLmu{g}\ddr^{I[x\mapsto c_B]}(A))$.

\subsubsection{Modification of Variable Valuations}
\label{sub:mod_val}
The soundness lemma for $\RGLtoFLC{(\cdot)}$ (\cref{lem:RGL2FLC_sound}) is stated for valuations that assign the same continuation to the fresh variables $u$ and $v$.
In the $\Rec x.g$ case the valuation changes inside the fixpoint, 
so the entry for $v$ has to be carried along.
This can safely be ignored, but a formal proof requires careful justification that the entry for $v$ does not influence the semantics.

To be specific,
note first that \cref{lem:RGL2FLC_sound} must assign $u,v$ to the \textit{same} continuation $w$,
and that we have
\[\ddl \RGLtoFLC{g}\ddr^{I[x\mapsto c_B, v\mapsto I(u)]}(A) = \ddl g\ddr^{I[x\mapsto c_B]}(I(u)(A)).\]
Formally, $v\mapsto I(u)$ must be retained.
Thus, in order to formally justify the reduction \cite{Abou_El_Wafa_2024}
\begin{align*}
   \mu B. (\N\ddl \RGLtoFLC{g}\ddr^{I[x\mapsto c_B]}(A)) &= \mu B. (\N\ddl g\ddr^{I[x\mapsto c_B]}(I(u)(A))) \\
  &=  \N \ddl\Rec x. g\ddr^I(I(u)(A)),
\end{align*}
which disregards $v\mapsto I(u)$, we prove the following 
\begin{isabelle}%
\isacommand{lemma}\isamarkupfalse%
\ Rgl{\isadigit{2}}Flc{\isacharunderscore}change{\isacharunderscore}v{\isacharcolon}
\ {\isasymdots}
\ \ \ \ {\isasymLongrightarrow}\ {\isacharparenleft}FLC{\isacharunderscore}sem\ N\ {\isacharparenleft}I{\isacharparenleft}Vee\ {\isacharcolon}{\isacharequal}\ u{\isacharparenright}{\isacharparenright}\ {\isacharparenleft}Rgl{\isacharunderscore}gm{\isadigit{2}}Flc\ g{\isacharparenright}{\isacharparenright}\ {\isacharequal}\ FLC{\isacharunderscore}sem\ N\ I\ {\isacharparenleft}Rgl{\isacharunderscore}gm{\isadigit{2}}Flc\ g{\isacharparenright}{\isachardoublequoteclose},
\end{isabelle}%
This confirms that the valuation on $v$ does not affect interpretation of $\RGLtoFLC{g}$, 
when $g$ is right-linear and has no $v$, has closed tests, and $I$ is a constant valuation outside of $u,v$ (these hypotheses are not shown).
This justifies dropping $v\mapsto I(u)$ in the above reduction.

\subsubsection{A Generalization from Closed Formulas}
\label{sub:closed}
The original proof of \cref{lem:rl2Flc_eq} (\cite{abouelwafa2024long}, page 19) relies on the following lemma: \noah{Please ensure that the long version is cited, where needed. the original does not have page 19.}

\begin{lemma}[
  \path{rl2Flc_param_eq_RGL2Flc_const}]
  \label[lem]{lem:rltoFlcEqRgltoFlcConst_original}
  Let $g$ be an \rlGL{} game with closed test sub-games, $f$ be a closed \rlGL{} formula. Let $I$ be a constant valuation. Then
  $\N\ddl \rltoLmu{g}\ddr^I = \N\ddl \RGLtoFLC{g}\ddr^I$,
  $\N\ddl \rltoLmu{f}\ddr^I = \N\ddl \RGLtoFLC{f}\ddr^I$.
\end{lemma}

The formalization reveals that the claimed generalization of \cref{lem:rl2Flc_eq} in \cite{Abou_El_Wafa_2024} proved via \cref{lem:rltoFlcEqRgltoFlcConst_original} requires an adaptation of the translation.
Suppose $\varphi$ is a formula, which is not necessarily closed. 
Replacing $x$ by a fresh atomic game $a_x$ to obtain $\tilde{\varphi}$ and interpreting with respect to a modified neighborhood structure $\N_I$ with $\N_I\ddl a_x\ddr =~I(x)$ is not sufficient.
For example consider $\varphi$ of the form $\langle x\rangle P$, where $x$ is a variable and $P$ is atomic:
Then $\rltoLmu{x} = x$, $\rltoLmu{(\langle x\rangle P)} = x$ and $\rltoLmu{(\langle a_x\rangle P)} = \langle a_x \rangle P$.
However, if $I(x)$ is not constant,then  $x$ and $\langle a_x \rangle P$ do not have the same semantics in \FLC{}.
Since this generalization is not required, this paper restricts \cref{lem:rl2Flc_eq} to closed formulas, which has been formally proved.

\paragraph{Left-closedness} Our formal proof for \cref{lem:rltoFlcEqRgltoFlcConst_original} differs from \cite{Abou_El_Wafa_2024} in that we assume \textit{left-closed} $g$ and $f$:
\begin{isabelle}%
\isacommand{lemma}\isamarkupfalse%
\ rl{\isadigit{2}}Flc{\isacharunderscore}param{\isacharunderscore}eq{\isacharunderscore}RGL{\isadigit{2}}Flc{\isacharunderscore}const{\isacharcolon}\isanewline
\ \ \isakeyword{assumes}\isamarkupfalse%
\ {\isachardoublequoteopen}is{\isacharunderscore}const{\isacharunderscore}val{\isacharunderscore}mod\ N\ I\ {\isacharbraceleft}Ju{\isacharcomma}\ Vee{\isacharbraceright}{\isachardoublequoteclose}\isanewline
\ \ \isakeyword{shows}\isamarkupfalse%
\ {\isasymdots}RGL{\isacharunderscore}gm{\isacharunderscore}left{\isacharunderscore}closed\ g {\isasymLongrightarrow}\isanewline
{\isacharparenleft}FLC{\isacharunderscore}sem\ N\ I\ {\isacharparenleft}rl{\isacharunderscore}gm{\isadigit{2}}Flc{\isacharunderscore}param\ t\ g{\isacharparenright}{\isacharparenright}\ {\isacharequal}\ FLC{\isacharunderscore}sem\ N\ I\ {\isacharparenleft}Rgl{\isacharunderscore}gm{\isadigit{2}}Flc\ g{\isacharparenright}{\isachardoublequoteclose}
\end{isabelle}%
This looks like a weaker result, but suffices for our translation from \GLs{},
because we prove that \GLs{} only translates to left-closed \rlGL{} formulas.

\section{Formalized Translation from \texorpdfstring{\GLs{}}{} to \texorpdfstring{\rlGL{}}{}}
\label{sec:trans_GLs_rlGL}
In this section we address the translation from \GLs{} to \rlGL{}, denoted by $\GLstorl{c}{(\cdot)}$ and parametrized over context $c$.
Most cases translate straightforwardly following \cite{Abou_El_Wafa_2024}.
However, the original does not provide a closed-form translation of $\alpha^*$ and instead merely proves the existence of a translation \cite[Theorem.~5.9]{Abou_El_Wafa_2024}.
In contrast, the formalization provides an explicit expression for this existential statement.
We introduce this expression in \cref{sub:rep_simult_fp}.

We present partial translation from \GLs{} to \rlGL{} below.
The full translation is in \cite[Sec.~5.4]{Abou_El_Wafa_2024}.
In the following,
the subscript $c_i$ denotes translation under sabotage context $c_i$.
The variables $y_e$ and $z_e$ are freshly generated with respect to the sabotage context $e$.
By freshly generated we intuitively mean they are all distinct, i.e., $y_e \neq z_e$, $y_e \neq y_{e'}$, $z_e \neq z_{e'}$, for every $e\neq e'$, and that $y_e$, $z_e$ are different from all the set of currently used variables (that we are permitted to write in formulas).
The pairs of occurrences of \text{\textbullet} means that these occurrences apply to \textit{any} context.
For example, $\GLstorl{c_1}{\alpha}\frac{z_{c_\text{\textbullet}}}{y_{c_\text{\textbullet}}}$ means substituting $y_{c_i}$ by $z_{c_i}$ in $\GLstorl{c_1}{\alpha}$ for any $i$ whenever such a pair is encountered.
In $y_{\text{\textbullet}}$ and $\beta^{\text{\textbullet}}$, the \text{\textbullet} can take the form of any context (but the same one for $y$ and $\beta$), not necessarily of the form $c_i$.

Our formalization systematically addresses fresh variable generation by encoding contexts as natural numbers.
We introduce the mechanism in \cref{sub:fresh_var_gen}.

\begin{definition}[\path{GLs_gm2RGL}, \path{GLs_fml2RGL}]
\label[def]{def:GLstorlGL}
Let $c$ be a sabotage context. Then the translation $(\cdot)^c$ \cite[Sec.~5.4]{Abou_El_Wafa_2024} from \GLs{} to \RGL{} is given mutually recursively as follows. For formulas let
\begin{align*}
\GLstorl{c}{(\langle\alpha\rangle\phi)} = \GLstorl{c}{\alpha}[(\GLstorl{\text{\textbullet}}{\phi}; \Test\bot)/y_\text{\textbullet}],
\end{align*}
and for games let
\begin{align*}
\GLstorl{c}{(\alpha;\beta)}=\GLstorl{c}{\alpha}[\GLstorl{\text{\textbullet}}{\beta}/y_\text{\textbullet}].
\end{align*}
For repetitions $\GLstorl{c}{(\alpha^*)}$, 
we postpone the definition until after \cref{thm:syn_Bekic}.
\end{definition}

The soundness of $\GLstorl{c}{(\cdot)}$ is  proved in \cite{Abou_El_Wafa_2024}:

\begin{theorem}[\path{GLs2RGL_sound}]
  \label{lem:GLs2RGLSound}
  Let~$\varphi$ be a \GLs{} formula, and $\alpha$ be a \GLs{} game. Let $I(y_e) = U\restriction e$ for every context $e$,
  where $U\restriction e$ is the constant effectivity function always returning $U\restriction e$.
  Let $c$ be a context. Then 
  \begin{align*}
      & \mathcal N \ddl \varphi\ddr_s \restriction c = \mathcal N \ddl \varphi^c\ddr(\nosab) \\
      & \mathcal N \ddl \alpha\ddr_s (U) \restriction c = \mathcal N \ddl \alpha^c\ddr^I(\nosab).
  \end{align*}
\end{theorem}

We note that the most significant proof engineering in development of \cref{lem:GLs2RGLSound} is not in the body of proof,
but rather in the construction of the backbone definitions and lemmas that formalize the statement of the theorem,
including providing an explicit formula for $\GLstorl{c}{(\alpha^*)}$.
Our next discussions focus on these constructions.

\subsection{Repetition as Simultaneous Fixpoint}
\label{sub:rep_simult_fp}
We define $\GLstorl{c}{(\alpha^*)}$ using the following idea.
Suppose we start with context $c$ and play rounds of $\alpha$.
In the end of one round, we happen to be in context $e$, and the next round is pending. 
Then Angel decides that she has reached the goal $y_e$ already, or to start another round of $\alpha$ under $e$, represented by $\alpha^e$.
If she chooses to start a new round, the variables~$y_\text{\textbullet}$ in $\alpha^e$ must be replaced by fixpoint variables $z_\text{\textbullet}$,
since she will face the same decision at the end of the new round.

The formal definition of $\GLstorl{c}{(\alpha^*)}$ requires a concept of reachability, as introduced below.

\begin{definition}[\path{ctx_set_exact_of}]
\label[def]{def:ctx_set_exact_of}
  The set of contexts reachable from $c$ by playing $\alpha$ is the set of contexts that agree with $c$ outside of atomic games in $\alpha$.
\end{definition}

The original \cite{Abou_El_Wafa_2024} defines the translation of \(\alpha^*\) only in the context without previous sabotage.
However, with \cref{def:ctx_set_exact_of} this easily generalizes to arbitrary contexts, which is necessary to formalize the translation of \(\alpha^*\), when atomics outside of $\alpha$ may already have be sabotaged.

So we let~$\alpha_i =~y_{c_i} \cup \alpha^{c_i}[z_\text{\textbullet}/y_\text{\textbullet}]$ where $[z_\text{\textbullet}/y_\text{\textbullet}]$ is substitution of any $y_c$ by $z_c$. 
Let $c_1,\dots,c_n$ be contexts reachable from $c$.
We want $(\alpha^*)^{c_i}$ to have semantics the $i$-th coordinate of $\Lfp F$, where $F$ is the following operator on vectors in $\W(|\N|)^n$

\begin{equation}
  \label{eqn:sem_subst_op}
    F:\begin{bmatrix}
    w_1 \\ w_2 \\ \dots  \\ w_n
\end{bmatrix} \mapsto \begin{bmatrix}
    \N\ddl\alpha_1\ddr^{I[\vec{x}\mapsto \vec{w}]} \\ \N\ddl\alpha_2\ddr^{I[\vec{x}\mapsto \vec{w}]} \\
    \dots \\
    \N\ddl\alpha_n\ddr^{I[\vec{x}\mapsto \vec{w}]}
\end{bmatrix}.
\end{equation}

Note $\Lfp F$ lives in $\W(|\N|)^n$.
Intuitively, it captures denotations of repeated plays of $\alpha$ under all contexts reachable from $c$.
The $i$-th coordinate of $\Lfp F$ is the projection of this collective denotation to the context $c_i$.
To represent this projection as scalar-valued nested fixpoint is the core of Beki\v{c} theorem.

The main problem is that $(\alpha^*)^{c_i}$ must exist in \GLs{} syntax, not only the semantic world. 
This is claimed in the following theorem.

\begin{theorem}[\path{nested_fp_game_exists_nodual}]
\label{thm:syn_Bekic}
  For variables $x_1,\dots,x_n$ and \rlGL{} games $\alpha_1,\dots,\alpha_n$, there exist \rlGL{} games $\beta_1,\dots,\beta_n$ such that

\begin{equation}
    \label{eqn:syn_Bekic}
    \mu \begin{bmatrix}
    w_1 \\ w_2 \\ \dots  \\ w_n
\end{bmatrix}. \begin{bmatrix}
    \N\ddl\alpha_1\ddr^{I[\vec{x}\mapsto \vec{w}]} \\ \N\ddl\alpha_2\ddr^{I[\vec{x}\mapsto \vec{w}]} \\
    \dots \\
    \N\ddl\alpha_n\ddr^{I[\vec{x}\mapsto \vec{w}]}
\end{bmatrix} = \begin{bmatrix}
    \N\ddl\beta_1\ddr^{I} \\ 
    \N\ddl\beta_2\ddr^{I} \\
    \dots \\
    \N\ddl\beta_n\ddr^{I}
\end{bmatrix}.
\end{equation}
\end{theorem}

We continue with the definition of $\GLstorl{c}{(\alpha^*)}$ as promised in \cref{def:GLstorlGL}.
Let $c_1,\dots,c_n$ be all contexts reachable from~$c$ by playing $\alpha$. This implies $c=c_i$ for some $i$. Let
\begin{align*}
& \GLstorl{c_i}{(\alpha^*)} = \Rec_i(z_{c_1},\dots,z_{c_n}). (y_{c_1}\cup \alpha^{c_1}\frac{z_{c_\text{\textbullet}}}{y_{c_\text{\textbullet}}},\dots,y_{c_n}\cup \alpha^{c_n}\frac{z_{c_\text{\textbullet}}}{y_{c_\text{\textbullet}}}).
\end{align*}
The $\Rec_i(\dots).(\dots)$ on the right side of the above equation represents $\beta_i$.

We will present a systematic proof of \cref{thm:syn_Bekic} in \cref{sub:syn_Bekic} after we develop enough formal lattice-theoretic machinery.
Intuitively, the existence of $\beta_i$ follows by iterating the binary Beki\v{c} theorem,
but we construct $\beta_i$ as iterated substitution, 
which witnesses the existence.
This is given below.

\begin{definition}[Iterated Substitution,
\path{iter_sub}]
\label[def]{def:iter_sub}
Let $x_1,\dots,x_n$ be variables and $\alpha_1,\dots,\alpha_n$ be \rlGL{} games. Let $B$ be a subset of $\{1..n\}$. Then
\begin{align*}
    & \itersub (i,\vec{x},\vec{\alpha},B)
    \coloneq \\
    & \Rec x_i. \big(\alpha_i[\itersub (k,\vec{x}, \vec{\alpha},B\setminus\{i\})/x_k]_{k\in B\setminus\{i\}}\big).
\end{align*}
\end{definition}

In the above definition, the substitution enclosed in the bracket $[\dots]$ sends each $x_k$ to a recursive call whenever $k\in B\setminus\{i\}$.

We can now provide an explicit formula for $\beta_i$, 
which is also the translated expression $\GLstorl{c_i}{(\alpha^*)}$, as follows.

\begin{definition}[Beki\v{c} Game, \path{Bekic_gm}]
\label[def]{def:bekic_gm}
  Let $x_1,\dots,x_n$ be variables and $\alpha_1,\dots,\alpha_n$ be \rlGL{} games. 
  Then
\begin{align*}
    & \Rec_i(x_1,\dots,x_n).(\alpha_1,\dots,\alpha_n)
    \coloneq \\
    & \mathsf{iter{\_}sub}(i,x_1,\dots,x_n,\alpha_1,\dots,\alpha_n,\{1..n\}).
\end{align*}
\end{definition}

\subsection{Implementation of Translation Syntax}
In this section, we explain the techniques behind the implementation of $\GLstorl{c}{(\alpha^*)}$.
In particular, we introduce fresh variable generation (\cref{sub:fresh_var_gen}) and iterated substitution (\cref{sub:iter_sub_trans}),
which are both essential in formulating \texttt{Bekic\_gm}.

\subsubsection{Fresh Variable Generation}
\label{sub:fresh_var_gen}
As hinted by various places on substitution (\Cref{sub:subst_intro,sub:syn_criteria}),
the implementation of lookup-based substitution follows from the need to substitute an unbounded number of variables,
such as $y_{c_\text{\textbullet}}$ and $z_{i,c_\text{\textbullet}}$ (\cref{def:GLstorlGL}).

This section discusses how to generate $y_{c_\text{\textbullet}}$ and $z_{i,c_\text{\textbullet}}$ in the first place.
The precise task is to map a context $c_\text{\textbullet}$ to unique numbers $y_{c_\text{\textbullet}}$ and $z_{i,c_\text{\textbullet}}$, 
where $c_\text{\textbullet}$ takes any value in $\vec c$, 
and $i$ is a number from 0 to the rank (tree depth of the AST) of $\alpha$.
The $z_{i,c_\text{\textbullet}}$ differs from \cref{def:GLstorlGL} as it depends on the level $i$ of the AST of $\alpha$.
The reason is $z_{i,c_\text{\textbullet}}$ is a bound variable (see \cref{def:iter_sub}) and is generated recursively at each level in \cref{def:GLstorlGL},
so we make $z_{i,c_\text{\textbullet}}$ distinct across levels.

We approach this problem in two steps.
In the first step, 
as is implemented in our Isabelle theory \texttt{Context\_Encoding},
we map each context $c$ to a unique natural number $\enc c$.
This is achieved by viewing $c$, 
a partial map from $\mathbb G$ to $\{\nosab, \diamond, \ssquare\}$,
as a vector of natural numbers as follows.
Firstly, we make an encoding of sabotage status $\nosab \mapsto 0, \diamond \mapsto 1, \ssquare \mapsto 2$.
Since each $c$ has finite support,
the set $\supp (c) \coloneq \{a\in \mathbb G: c(a) \neq 0\}$ is finite.
Hence $c$ can be viewed as natural number,
with non-zero digits on $\supp(c)$ and zeros elsewhere.
Upon choosing a base,
we can let $\enc c$ be the unique natural number associated to $c$ in that base.
The \texttt{HOL-Library.Nat\_Bijection} library provides infrastructure for base $2^k$ numbers, and we choose $k=2$ to accommodate the set $\{\nosab, \diamond, \ssquare\}$.

In our second step, we use $\enc c$ to generate the unique numbers $y_c$ (\texttt{y\_of}) and $z_{i,c}$ (\texttt{z\_of}).
This is easy with the \texttt{Nat\_Bijection} library, which provides a pairing function \isa{prod{\isacharunderscore}encode\ {\isacharcolon}{\isacharcolon}\ {\isachardoublequoteopen}nat\ {\isasymtimes}\ nat\ {\isasymRightarrow}\ nat}.
We define $y_c$ and $z_{i,c}$ to be \isa{prod{\isacharunderscore}encode{\isacharparenleft}m{\isacharcomma}\ n{\isacharparenright}},
where the first component $m$ distinguishes $y_c$ and $z_{i,c}$,
and the second component distinguishes $z_{i,c}$ according to $i$ via another layer of \isa{prod{\isacharunderscore}encode}.

\subsubsection{Iterated Substitution and Translation}
\label{sub:iter_sub_trans}
With context encoding and substitution, 
we are finally able to build $\itersub$ as follows.
In the code below, \textit{xs} corresponds to $x_1,\dots,x_n$ and \textit{gs} corresponds to $\alpha_1,\dots,\alpha_n$ in \cref{def:iter_sub}.
\begin{isabelle}%
\isacommand{function}\isamarkupfalse%
\ iter{\isacharunderscore}sub{\isacharcolon}{\isacharcolon}{\isachardoublequoteopen}nat\ {\isasymRightarrow}\ {\isacharparenleft}nat\ list{\isacharparenright}\ {\isasymRightarrow}\ {\isacharparenleft}RGL{\isacharunderscore}game\ list{\isacharparenright}\ {\isasymRightarrow}\ {\isacharparenleft}nat\ set{\isacharparenright}\ {\isasymRightarrow}\ RGL{\isacharunderscore}game{\isachardoublequoteclose}\ \isakeyword{where}\isamarkupfalse%
\isanewline
\ \ {\isachardoublequoteopen}iter{\isacharunderscore}sub\ i\ xs\ gs\ B\ {\isacharequal}\ {\isacharparenleft}\isakeyword{if}\ i\ {\isasymnotin}\ {\isacharbraceleft}{\isadigit{1}}{\isacharcolon}{\isacharcolon}nat{\isachardot}{\isachardot}length\ xs{\isacharbraceright}\ \isakeyword{then}\ undefined\ \isakeyword{else}\ \isakeyword{if}\ i\ {\isasymnotin}\ B\ \isakeyword{then}\ undefined\ \isakeyword{else}\isanewline
\ \ \ \ {\isacharparenleft}\textsf{\textbf{r}}\ {\isacharparenleft}xs\ {\isacharbang}\ {\isacharparenleft}i{\isacharminus}{\isadigit{1}}{\isacharparenright}{\isacharparenright}\ {\isachardot}\ subst{\isacharunderscore}gm\ {\isacharparenleft}{\isasymlambda}xk{\isachardot}\ \isakeyword{if}\ ListMem\ xk\ xs\ {\isasymand}\ {\isacharparenleft}ls{\isacharunderscore}idx\ xs\ xk\ {\isacharplus}\ {\isadigit{1}}{\isacharparenright}\ {\isasymin}\ {\isacharparenleft}B{\isacharminus}{\isacharbraceleft}i{\isacharbraceright}{\isacharparenright}\ \isakeyword{then}\ Some\ {\isacharparenleft}iter{\isacharunderscore}sub\ {\isacharparenleft}ls{\isacharunderscore}idx\ xs\ xk\ {\isacharplus}\ {\isadigit{1}}{\isacharparenright}\ xs\ gs\ {\isacharparenleft}B{\isacharminus}{\isacharbraceleft}i{\isacharbraceright}{\isacharparenright}{\isacharparenright}\ \isakeyword{else}\ None{\isacharparenright}\ {\isacharparenleft}gs\ {\isacharbang}\ {\isacharparenleft}i{\isacharminus}{\isadigit{1}}{\isacharparenright}{\isacharparenright}{\isacharparenright}{\isacharparenright}{\isachardoublequoteclose}%
\end{isabelle}%
Note the membership checks \isa{i\ {\isasymnotin}\ {\isacharbraceleft}{\isadigit{1}}{\isacharcolon}{\isacharcolon}nat{\isachardot}{\isachardot}length\ xs{\isacharbraceright}} and \isa{i\ {\isasymnotin}\ B} that default to \textit{undefined}.
These give a custom termination proof by ensuring the cardinality \isa{card\ {\isacharparenleft}B\ {\isasyminter}\ {\isacharbraceleft}{\isadigit{1}}{\isachardot}{\isachardot}length\ xs{\isacharbraceright}{\isacharparenright}} decreases through each recursive call, as
the two checks ensure that $i\in B \cap \{1..\textit{length }xs\}$ in any execution of $\itersub$,
and the recursive call would be supplied the argument
$B\setminus\{i\}$,
which must have 1 fewer element than $B$ when the checks hold.

The Beki\v{c} game of \cref{def:bekic_gm} is then an easy application:
\begin{isabelle}%
\isacommand{abbrev}\isamarkupfalse%
\ Bekic{\isacharunderscore}gm{\isacharcolon}{\isacharcolon}\ {\isachardoublequoteopen}nat\ list\ {\isasymRightarrow}\ RGL{\isacharunderscore}game\ list\ {\isasymRightarrow}\ nat\ {\isasymRightarrow}\ RGL{\isacharunderscore}gm{\isachardoublequoteclose}\ \isakeyword{where}
\ \ {\isachardoublequoteopen}Bekic{\isacharunderscore}gm\ xs\ gs\ j\ {\isasymequiv}\ iter{\isacharunderscore}sub\ j\ xs\ gs\ {\isacharbraceleft}{\isadigit{1}}{\isacharcolon}{\isacharcolon}nat{\isachardot}{\isachardot}length\ xs{\isacharbraceright}{\isachardoublequoteclose}%
\end{isabelle}%

Finally we translate $(\alpha^*)$.
In the following, 
\textit{GLs-gm2RGL} is Isabelle code for $\GLstorl{c}{(\cdot)}$,
with three arguments aligned as follows.
The arguments correspond exactly to those for $\itersub$ (\cref{def:iter_sub}), namely
\begin{itemize}
  \item \isa{\isaZs{{\isacharparenleft}GLs{\isacharunderscore}gm{\isacharunderscore}rk\ {\isasymalpha}{\isacharparenright}\ {\isacharparenleft}\isaCs{c\ {\isasymalpha}}{\isacharparenright}}}: The list of recursion variables $x_1$ to $x_n$ in \cref{def:iter_sub}.
  The rank \isa{GLs{\isacharunderscore}gm{\isacharunderscore}rk\ {\isasymalpha}} stands for the current level at the AST. 
  Also, \isaCs{c\ {\isasymalpha}} stands for the list of contexts reachable from $c$ by $\alpha$;
  \item \isa{v{\isacharunderscore}to{\isacharunderscore}l...}: The list, converted from and isabelle \textit{v}ector, of games $\alpha_1$ to $\alpha_n$ for \cref{def:iter_sub}, which in this case is of the form $\alpha_i =~y_{c_i} \cup \alpha^{c_i}[z_\text{\textbullet}/y_\text{\textbullet}]$;
  \item \isa{{\isacharparenleft}cx{\isacharunderscore}idx\ c\ c\ {\isasymalpha}\ {\isacharplus}\ {\isadigit{1}}{\isacharparenright}}: The number $i$, for $c=c_i$. Recall $i$ corresponds to the index of $c$ in the list $c_1,\dots,c_n$ of contexts reachable from $c$ by $\alpha$, 
  and we implement it as such.
\end{itemize}

\begin{isabelle}%
\ \ {\isacharbar}\ {\isachardoublequoteopen}GLs{\isacharunderscore}gm{\isadigit{2}}RGL\ c\ {\isacharparenleft}{\isasymalpha}\ensuremath{^{*}}{\isacharparenright}\ {\isacharequal}\isanewline
\ \ \ \ \ \ Bekic{\isacharunderscore}gm\isanewline
\ \ \ \ \ \ \ \ {\isacharparenleft}\isaZs{{\isacharparenleft}GLs{\isacharunderscore}gm{\isacharunderscore}rk\ {\isasymalpha}{\isacharparenright}\ {\isacharparenleft}\isaCs{c\ {\isasymalpha}}{\isacharparenright}}{\isacharparenright}\isanewline
\ \ \ \ \ \ \ \ {\isacharparenleft}v{\isacharunderscore}to{\isacharunderscore}l\ {\isacharparenleft}length\ {\isacharparenleft}\isaCs{c\ {\isasymalpha}}{\isacharparenright}{\isacharparenright}\isanewline
\ \ \ \ \ \ \ \ \ \ {\isacharparenleft}{\isasymlambda}n\ {\isasymin}\ {\isacharbraceleft}{\isadigit{1}}{\isacharcolon}{\isacharcolon}nat{\isachardot}{\isachardot}length\ {\isacharparenleft}\isaCs{c\ {\isasymalpha}}{\isacharparenright}{\isacharbraceright}{\isachardot}\isanewline
\ \ \ \ \ \ \ \ \ \ \ \ RGL{\isacharunderscore}Var\ {\isacharparenleft}\isaY{{\isacharparenleft}{\isacharparenleft}\isaCs{c\ {\isasymalpha}}{\isacharparenright}\ {\isacharbang}\ {\isacharparenleft}n\ {\isacharminus}\ {\isadigit{1}}{\isacharparenright}{\isacharparenright}}{\isacharparenright}\isanewline
\ \ \ \ \ \ \ \ \ \ \ \ \ \ {\isasymunion}{\isasymunion}\ subst{\isacharunderscore}gm\isanewline
\ \ \ \ \ \ \ \ \ \ \ \ \ \ \ \ {\isacharparenleft}{\isasymlambda}y{\isachardot}\ \isakeyword{if}\ ListMem\ y\ {\isacharparenleft}\isaYs{{\isacharparenleft}\isaCs{c\ {\isasymalpha}}{\isacharparenright}}{\isacharparenright}\isanewline
\ \ \ \ \ \ \ \ \ \ \ \ \ \ \ \ \ \ \isakeyword{then}\ Some\ {\isacharparenleft}RGL{\isacharunderscore}Var\ {\isacharparenleft}\isaZ{{\isacharparenleft}GLs{\isacharunderscore}gm{\isacharunderscore}rk\ {\isasymalpha}{\isacharparenright}\ {\isacharparenleft}\isaCs{c\ {\isasymalpha}}\ {\isacharbang}\ {\isacharparenleft}ls{\isacharunderscore}idx\ {\isacharparenleft}\isaYs{{\isacharparenleft}\isaCs{c\ {\isasymalpha}}{\isacharparenright}}{\isacharparenright}\ y{\isacharparenright}{\isacharparenright}}{\isacharparenright}{\isacharparenright}\isanewline
\ \ \ \ \ \ \ \ \ \ \ \ \ \ \ \ \ \ \isakeyword{else}\ None{\isacharparenright}\isanewline
\ \ \ \ \ \ \ \ \ \ \ \ \ \ \ \ {\isacharparenleft}GLs{\isacharunderscore}gm{\isadigit{2}}RGL\ {\isacharparenleft}{\isacharparenleft}\isaCs{c\ {\isasymalpha}}{\isacharparenright}\ {\isacharbang}\ {\isacharparenleft}n\ {\isacharminus}\ {\isadigit{1}}{\isacharparenright}{\isacharparenright}\ {\isasymalpha}{\isacharparenright}{\isacharparenright}{\isacharparenright}\isanewline
\ \ \ \ \ \ \ \ {\isacharparenleft}cx{\isacharunderscore}idx\ c\ c\ {\isasymalpha}\ {\isacharplus}\ {\isadigit{1}}{\isacharparenright}{\isachardoublequoteclose}%
\end{isabelle}%

\paragraph{Free Variables in $(\alpha^*)^c$}
With our lookup substitution mechanism (\cref{sub:subst_intro}),
the characterization of free variables (FVs) in translated \GLs{} expressions becomes complex.
For example in (\texttt{GLs2RGL\_fv\_dec\_ctx\_set\_exact}),
the goal is to show free variables of \isa{{\isachardoublequoteopen}GLs{\isacharunderscore}gm{\isadigit{2}}RGL\ c\ {\isacharparenleft}{\isasymalpha}\ensuremath{^{*}}{\isachardot}{\isacharparenright}} are of the form $y_{e}$,
where \textit{e} is reachable from $c$ by $\alpha$.
We have the following chain of subtle case distinctions:
(1) FVs of \textit{Bekic-gm(zs,gs,i)} lie in the union of FVs of list of games \textit{gs}.\ 
(2) FVs of \textit{gs}, in our case $y_{c_i} \cup\alpha^{c_i}[z_\text{\textbullet} / y_\text{\textbullet}]$, are either $y_{c_i}$ or FVs in $\alpha^{c_i}[z_\text{\textbullet} / y_\text{\textbullet}]$.\ 
(3) For $\alpha^{c_i}[z_\text{\textbullet} / y_\text{\textbullet}]$, an FV lies either in $\alpha^{c_i}$ or in the image of \textit{subst-gm}, namely a $z_\text{\textbullet}$.
(4) A separate lemma (\texttt{iter\_sub\_not\_fv}) shows $z_\text{\textbullet}$ is never an FV of the expression \textit{Bekic-gm(zs,gs,i)} when $z_\text{\textbullet}$ is part of \textit{zs}.
This example shows how formalization precisely uncovers inner workings of substitution, which is often treated informally.
However, the formal proof above is intricate,
and a systematic modularization of such FV characterization problems is an interesting direction for future work.

\paragraph{Left-closedness of $\itersub$}
One requirement for $\GLstorl{c}{(\alpha^*)}$ is right-linearity, so that the translation to \Lmu{} that follows is well-defined. 
Thus, we need to prove right-linearity of $\itersub (i, xs, gs, B)$.
The verification of this is complex for two reasons:
(1) Right-linearity \textit{rl\_gm} contains a per-variable condition \textit{rl\_gm\_in x} (see \cref{rlGL}),
(2) the inductive invariant would quantify over \textit{xs} because of (1).
We work around this problem by using the \textit{left-closed} condition (introduced in \cref{sub:inductive_fragment}) that does not depend on variables.
We are able to prove in \texttt{iter\_sub\_rl\_gs\_rl} that left-closedness of \textit{gs} leads to right-linearity of $\itersub (i, xs, gs, B)$.

\section{The Generalized Beki\v{c} Theorem}
\label{sec:Bekic}
In this section, we discuss the formal proof of \cref{thm:syn_Bekic}, which rests on an explicit formulation of the $n$-ary Beki\v{c} theorem (\cref{thm:general_bekic}).

\begin{figure}[t]
  \centering
  \includegraphics[width=\columnwidth]{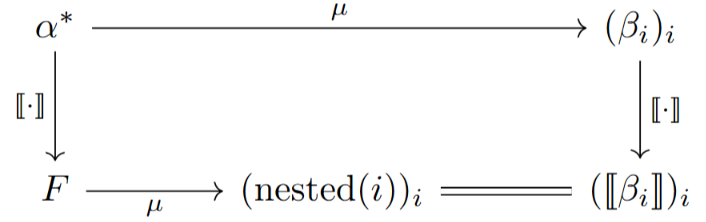}
  \caption{Unrolling of semantic fixpoint into $\nested$ equals the semantics of $\beta_i$}
  \Description{A commuting square whose lower right corner is an equality between two expressions.}
  \label{fig:Bekic_schematics}
\end{figure}

\paragraph{Two Beki\v{c} theorems}
There are two statements in this paper that we call Beki\v{c} theorems, with different roles.
The \emph{syntactic} Beki\v{c} theorem (\cref{thm:syn_Bekic}) is about the logic: the \lfpmath{} of the operator $F$ induced by \rlGL{} games $\alpha_1,\dots,\alpha_n$ is given by the semantics of \rlGL{} games $\beta_1,\dots,\beta_n$.
The \emph{general} (semantic) Beki\v{c} theorem (\cref{thm:general_bekic}) is about lattices: 
the $i$-th coordinate of \lfpmath{} of any monotone $f$ on a product  lattice is $\nested (n,i,B_\bot,f)$, an expression built from $n$ scalar \lfpmath{}s.
The syntactic theorem is derived from the general one in two steps:
(1) Instantiating the general theorem with $L_i=\W(|\N|)$ and $f=F$ gives $\Lfp F=(\nested (n,i,B_\bot,F))_i$. This step is purely lattice-theoretic and uses the product lattice library of \cref{sub:prod_lattice}.
(2) \cref{thm:nested__iter_sub} shows that $\nested (n,i,B_\bot,F)$ is the semantics of the game $\itersub (i,\vec x,\vec\alpha,\{1..n\})$ of \cref{def:iter_sub}. This is the only step where syntax enters, so $\beta_i=\itersub (i,\vec x,\vec\alpha,\{1..n\})$ witness \cref{thm:syn_Bekic}.
The concept is illustrated in \cref{fig:Bekic_schematics}.

\subsection{The \texorpdfstring{$\nested$}{} Construction}
\label{sub:nested}
Let $L_1, \dots, L_n$ be complete lattices, 
and equip $\Pi_{i=1}^n L_i$ with the product lattice structure. 
Let $f:\Pi_{i=1}^n L_i \rightarrow \Pi_{i=1}^n L_i$ be a monotone map.
Let $f_i = \pi_i \circ f$ so we write $f = (f_1,\dots,f_n)$.

A partial map $B$ can be viewed as a set of key-value pairs. 
The expression $B(i\mapsto x)$ denotes the partial map that agrees with $B$ except sending $i$ to $x$. 
The symbol $\bot$ denotes the value \texttt{undefined}.

Throughout this section, we only consider LFPs (i.e., $\mu$).
Dual statements about GFP (i.e., $\nu$) can be obtained from the arguments for $\mu$ by reversing the inclusions.

Intuitively, $\nested(n,i,B,f)$ solves for the $i$-th coordinate as follows. 
We bind $x_i$ by a least fixpoint. 
For every other coordinate $j$, 
the argument of $f_i$ is either already fixed (recorded in $B$) or is itself the $j$-th nested fixpoint, 
computed with $x_i$ now fixed.

\begin{definition}[\path{nested}]
    \label[def]{def:nested}
    For each $i\in\{1..n\}$, the $i$-th \textbf{nested fixpoint} for $f$ of $n$ variables and partial map $B:\{1\dots n\}\rightharpoonup (\bigsqcup_{i=1}^n L_i)$ is given by
    \begin{equation}
    \label{eqn:nested}
        \nested(n,i,B,f) \equiv \mu x_i.\,f_i\big(\args{f}(i,x_i,B)\big).
    \end{equation}
    Here $\args{f}(i,x,B)$ is the vector of arguments for $f_i$ whose $j$-th entry is
    \[
      \args{f}(i,x,B)_j=\begin{cases}
        x & \text{if } j=i,\\
        B(j) & \text{if } j\in\dom B,\\
        \nested(n,j,B(i\mapsto x),f) & \text{otherwise.}
      \end{cases}
    \]
    Let $B_\bot$ be the partial map that returns $\bot$ for every $i\in\{1..n\}$.
    Then the $i$-th \textbf{lexicographic nested fixpoint} of $n$ variables for $f$ is given by $\nested (n,i,B_\bot,f)$.
    This is the instance used in \cref{thm:general_bekic}.
\end{definition}
$\nested$ is structurally similar to $\itersub$ (\cref{def:iter_sub}).
Both unroll the same recursion. 
$\nested$ does so on the semantic side, 
on lattice elements with $\mu$, 
whereas $\itersub$ does so on the syntactic side, 
on games with $\Rec$ and substitution. 

The formula $\nested$ has the following Isabelle signature:
\begin{isabelle}%
\isacommand{function}\isamarkupfalse%
\ nested{\isacharcolon}{\isacharcolon}\ {\isachardoublequoteopen}{\isacharprime}a\ gorder\ list\ {\isasymRightarrow}\ nat\ {\isasymRightarrow}\ {\isacharparenleft}nat\ {\isasymRightarrow}\ {\isacharprime}a\ option{\isacharparenright}\ {\isasymRightarrow}\ {\isacharparenleft}{\isacharparenleft}nat\ {\isasymRightarrow}\ {\isacharprime}a{\isacharparenright}\ {\isasymRightarrow}\ {\isacharparenleft}nat\ {\isasymRightarrow}\ {\isacharprime}a{\isacharparenright}{\isacharparenright}\ {\isasymRightarrow}\ {\isacharprime}a{\isachardoublequoteclose}%
\end{isabelle}%
which has \textit{'a gorder},
a record for ordered set in \texttt{HOL-Algebra}.

\begin{example}
  \cref{eqn:nested} intuitively captures the lexicographic order. 
  To see its shape, suppose $n=3$ and we have
  \begin{align*}
    & \nested(3,1,B_\bot,f) = \\
    & \quad \mu x_1. f_1(x_1,\mu x_2.f_2(x_1,x_2,\mu x_3. f_3(x_1,x_2,x_3)),\\
    & \qquad \mu x_3. f_3(x_1,\mu x_2.f_2(x_1,x_2,x_3),x_3)).
  \end{align*}
\end{example}

\begin{theorem}[Beki\v{c}, general form, \path{general_Bekic}]
\label{thm:general_bekic}
    Let $L_1,\dots,L_n$ be complete lattices. Let $f:\Pi_{i=1}^n L_i\rightarrow \Pi_{i=1}^n L_i$ be a monotone function. Then
    \begin{equation}
        \label{eqn:general_Bekic}
        \mu \begin{bmatrix}
        x_1 \\ x_2 \\ \dots \\ x_n
    \end{bmatrix}. \begin{bmatrix}
        f_1(x_1,\dots,x_n) \\ f_2(x_1,\dots,x_n) \\ \dots \\ f_n(x_1,\dots,x_n)
    \end{bmatrix} = \begin{bmatrix}
        \nested(n,1,B_\bot,f) \\ \nested(n,2,B_\bot,f) \\ \dots \\ \nested(n,n,B_\bot,f)
    \end{bmatrix}.
    \end{equation}
    In words, for any $i=1,\dots,n$, the $i$-th coordinate of the fixpoint~$\mu\vec{x}. f$ is equal to
    $
    \nested (n,i,B_\bot,f)
    $.
\end{theorem}

A proof of this theorem is given in \cref{sub:general_Bekic_proof}.

\subsection{Implementation of the Generalized Beki\v{c} Theorem}
The statement of generalized Beki\v{c} theorem, \cref{thm:general_bekic}, is implemented as follows.
In particular, the theorem takes as parameter a list of ordered set \textit{Ls}.
We assume \textit{cart-prod-lattice Ls} satisfies the locale assumption,
corresponding to the assumption for $L_1,\dots,L_n$ in \cref{thm:general_bekic}.
\begin{isabelle}
\isakeywordONE{theorem}\isamarkupfalse%
\ general{\isacharunderscore}{\kern0pt}Bekic{\isacharcolon}{\kern0pt}\isanewline
\ \ \isakeywordTWO{fixes}\ F{\isacharcolon}{\kern0pt}{\isacharcolon}{\kern0pt}{\isachardoublequoteopen}{\isacharparenleft}{\kern0pt}nat\ {\isasymRightarrow}\ {\isacharprime}{\kern0pt}a{\isacharparenright}{\kern0pt}\ {\isasymRightarrow}\ {\isacharparenleft}{\kern0pt}nat\ {\isasymRightarrow}\ {\isacharprime}{\kern0pt}a{\isacharparenright}{\kern0pt}{\isachardoublequoteclose}\isanewline
\ \ \isakeywordTWO{assumes}\ a{\isacharunderscore}{\kern0pt}car{\isacharcolon}{\kern0pt}{\isachardoublequoteopen}F\ {\isasymin}\ carrier\ {\isacharparenleft}{\kern0pt}{\isasymOtimes}Ls{\isacharparenright}{\kern0pt}\ {\isasymrightarrow}\isactrlsub E\ carrier\ {\isacharparenleft}{\kern0pt}{\isasymOtimes}Ls{\isacharparenright}{\kern0pt}{\isachardoublequoteclose}\isanewline
\ \ \isakeywordTWO{and}\ a{\isacharunderscore}{\kern0pt}mono{\isacharcolon}{\kern0pt}{\isachardoublequoteopen}Mono\isactrlbsub {\isasymOtimes}Ls\isactrlesub \ F{\isachardoublequoteclose}\isanewline
\ \ \isakeywordTWO{and}\ cart{\isacharunderscore}{\kern0pt}prod{\isacharunderscore}{\kern0pt}lattice{\isacharcolon}{\kern0pt}\ {\isachardoublequoteopen}cart{\isacharunderscore}{\kern0pt}prod{\isacharunderscore}{\kern0pt}lattice\ Ls{\isachardoublequoteclose}\isanewline
\ \ \isakeywordTWO{shows}\ {\isachardoublequoteopen}LFP\isactrlbsub {\isasymOtimes}Ls\isactrlesub \ F\ {\isacharequal}{\kern0pt}\ {\isacharparenleft}{\kern0pt}{\isasymlambda}i{\isasymin}{\isacharbraceleft}{\kern0pt}{\isadigit{1}}{\isachardot}{\kern0pt}{\isachardot}{\kern0pt}length\ Ls{\isacharbraceright}{\kern0pt}{\isachardot}{\kern0pt}\ nested\ Ls\ i\ Bot\ F{\isacharparenright}{\kern0pt}{\isachardoublequoteclose}
\isanewline
\isakeywordONE{Proof} \dots \isanewline
\isakeywordONE{interpret}\isamarkupfalse%
\ Ls{\isacharcolon}{\kern0pt}\ cart{\isacharunderscore}{\kern0pt}prod{\isacharunderscore}{\kern0pt}lattice\ Ls\isanewline
\isakeywordONE{interpret}\isamarkupfalse%
\ Ls{\isacharunderscore}{\kern0pt}i{\isacharunderscore}{\kern0pt}sub{\isacharcolon}{\kern0pt}\ cart{\isacharunderscore}{\kern0pt}prod{\isacharunderscore}{\kern0pt}lattice\ {\isachardoublequoteopen}Sp{\isacharunderscore}{\kern0pt}Ls\ i\ Ls{\isachardoublequoteclose}%
\end{isabelle}

Note that the theorem is not stated in the context of a fixed \path{cart_prod_lattice}. 
In fact it must not be, since we need induction hypothesis for \path{cart_prod_lattice} of various lengths.
Instead, we use the \textbf{interpret} command to instantiate locales on-the-fly for sublists of \textit{Ls}.
In particular, we can \textbf{interpret} a locale to instantiate some results needed for induction hypothesis, then apply it on the interpreted structure.

We instantiate our locales with neighborhood structures. 
For a neighborhood structure $\N$, first we have \path{semantic_struct} which stands for the poset $\W(|\N|)$.
Next, given any $n$, we repeat this structure $n$ times and get a list of posets \texttt{nary\_semantic\_locale\_list\ N\ n}.
In the following snippet,
we claim that \texttt{nary\_semantic\_locale\_list\ N\ n} can be organized into a product lattice \path{cart_prod_lattice}.

\begin{isabelle}
\isakeywordONE{lemma}\isamarkupfalse%
\ nary{\isacharunderscore}{\kern0pt}semantic{\isacharunderscore}{\kern0pt}locale{\isacharcolon}{\kern0pt}\isanewline
\ \ \isakeywordTWO{fixes}\ N{\isacharcolon}{\kern0pt}{\isacharcolon}{\kern0pt}{\isachardoublequoteopen}RGL{\isacharunderscore}{\kern0pt}ground{\isacharunderscore}{\kern0pt}type\ Nbd{\isacharunderscore}{\kern0pt}Struct{\isachardoublequoteclose}\isanewline
\ \ \ \ \isakeywordTWO{and}\ n{\isacharcolon}{\kern0pt}{\isacharcolon}{\kern0pt}{\isachardoublequoteopen}nat{\isachardoublequoteclose}\isanewline
\ \ \isakeywordTWO{assumes}\ {\isachardoublequoteopen}n{\isachargreater}{\kern0pt}{\isadigit{0}}{\isachardoublequoteclose}\ \isakeywordTWO{and}\ {\isachardoublequoteopen}is{\isacharunderscore}{\kern0pt}nbd{\isacharunderscore}{\kern0pt}struct\ N{\isachardoublequoteclose}\isanewline
\isakeywordTWO{shows}\ {\isachardoublequoteopen}cart{\isacharunderscore}{\kern0pt}prod{\isacharunderscore}{\kern0pt}lattice\ {\isacharparenleft}{\kern0pt}nary{\isacharunderscore}{\kern0pt}semantic{\isacharunderscore}{\kern0pt}locale{\isacharunderscore}{\kern0pt}list\ N\ n{\isacharparenright}{\kern0pt}{\isachardoublequoteclose}
\end{isabelle}

\subsection{Proof of the Generalized Beki\v{c} Theorem}
\label{sub:general_Bekic_proof}
The proof of \cref{thm:general_bekic} adapts the proof for the binary Beki\v{c} theorem in textbook \cite{arnold2001rudiments}.

\textit{Notation.} 
Throughout the section, denote by $a_i$ the $i$-th component of the vectorial fixpoint $\mu\vec{x},f$. 
Further denote by $a_i'$ the $i$-th lexicographic nested fixpoint of $f$. 
Write~$E_{i,a_i}(\vec y)$ for an $(n-1)$-ary vector $\vec y= (y_1,\dots,y_{n-1})$ as the $n$-ary vector $(y_1,\dots, a_i,\dots,y_{n-1})$, adding $a_i$ to the $i$-th slot, shifting every $y_k$ for $k\geq i$ backwards. 
We write $Sp_{i,a_i}f$ as the function from $L_1\times \dots\times L_{i-1} \times L_{i+1} \times \dots\times L_n$ to itself given by~$\pi_{(1,\dots,i-1,i+1,\dots,n)} \circ f\circ E_{i,a_i}$. 
In words, for an input $(n-1)$-ary vector $\vec y$, we add $a_i$ to the $i$-th position, apply $f$, then remove the $i$-th position from the image. 
For a partial map with domain contained in $\{1..n\}$, we write $Sp_j B$ for the partial map with domain contained in $\{1..n-1\}$ that evaluates to $B(k)$ for $k\in\{1..j-1\}$ and $B(k+1)$ for $k\in \{j..n-1\}$. 
We write $B(i\mapsto x)$ as the partial map that agrees with $B$ everywhere except sending $i$ to $x$.
 
The task is to show $a_i=a_i'$. 
Let us begin the proof of \cref{thm:general_bekic} by induction on $n$. 
When $n=1$, we get $\mu x_1. f(x_1)$ and there is nothing to prove. 
The next lemma captures the relation between $\nested$ of arity $n$ and that of $n-1$ for use in the inductive step.

\begin{theoremEnd}{lemma}[Shift Lemma, \path{nested_sp_compat}]
\label[lem]{lem:shift}
    Let $i,j\in \{1\dots n\}$, where $n>1$. Let $b_j\in L_j$. Let $B$ be a partial map. Then
    \begin{multline*}
        \label{eqn:shift}
        \nested(n,i,B(j\mapsto b_j), f) = \\
        \begin{cases}
            \nested(n-1,i,Sp_jB,Sp_{j,b_j}f) & \text{ if } i<j \\
            \nested(n-1,i-1,Sp_jB,Sp_{j,b_j}f) & \text{ if } i>j.
        \end{cases}
    \end{multline*}
\end{theoremEnd}

\begin{proofEnd}
Proceed by induction on the number of unbound coordinates in $B$. We assume $B$ does not bind $j$ so that $B(j\mapsto a_j)$ is a genuine modification. Hence $B$ has at least 1 unbound coordinate. The base case says $B$ only has 1 unbound coordinate and that has to be $j$. Then LHS reduces to 
\begin{displaymath}
  \mu x_i.f_i(B(1),\dots,a_j,\dots,B(n))=f_i(B(1),\dots,a_j,\dots,B(n)).
\end{displaymath}
Meanwhile RHS has $B$ binding every coordinate $1,\dots\hat j\dots,n$, 
as $Sp_{j,a_j}f$ acts on $L_1\times\dots\times \widehat L_j\times \dots\times L_n$. 
When $i<j$, 
RHS reduces to $\mu x_i.(Sp_{j,a_j}f)_i(B(1),\dots,\widehat {B(j)},\dots,B(n)) = \mu x_i.f_i(B(1),\dots,a_j,\dots,B(n))=f_i(B(1),\dots,a_j,\dots,B(n))$.

When $i>j$, RHS takes the value 
\begin{align*}
  & \mu y_{i-1}.(Sp_{j,a_j}f)_{i-1}(B(1),\dots,\widehat{B(j)},\dots,B(n)) \\
  = & \mu y_{i-1}.f_i(B(1),\dots,a_j,\dots,B(n)) \\
  = & f_i(B(1),\dots,a_j,\dots,B(n)).
\end{align*}
So the base case is proven.

For the inductive case, consider $i<j$. Unwrap the definition of LHS to get 
\[
 \mu x_i.f_i\big(\args{f}(i,x_i,B(j\mapsto a_j))\big).
\]

Since $B(i\mapsto x_i)$ has one fewer unbound coordinate than $B$, the induction hypothesis can be applied to yield
\begin{align*}
& \nested(n,k,B(j\mapsto a_j,i\mapsto x_i),f) = \\
& \begin{cases}
    \nested(n-1,k,Sp_j(B(i\mapsto x_i)), Sp_{j,a_j}f)  & \text{if } k<j\\
    \nested(n-1,k-1,Sp_j(B(i\mapsto x_i)), Sp_{j,a_j}f)  & \text{if } k>j
\end{cases}.
\end{align*}

Note that $Sp_j(B(i\mapsto x_i))=Sp_jB(i\mapsto x_i)$ when $i<j$. Hence, with a map of coordinates $h\in\{1,\dots,n-1\}$ to $k\in\{1,\dots n\}$ skipping $j$, the expression $f_i\big(\args{f}(i,x_i,B(j\mapsto a_j))\big)$ evaluates to
\[
 (Sp_{j,a_j}f)_i\big(\args{Sp_{j,a_j}f}(i,x_i,Sp_jB)\big).
\]
Adding $\mu x_i$ at the front we get equality to RHS.

When $i>j$, unwrap the LHS to get the same expression. We have a symmetric induction hypothesis, so it can be applied in the same manner to yield
\begin{align*}
 & \nested(n,k,B(j\mapsto a_j,i\mapsto x_i),f) = \\
 & \begin{cases}
    \nested(n-1,k,Sp_j(B(i\mapsto x_i)), Sp_{j,a_j}f)  & \text{if } k<j\\
    \nested(n-1,k-1,Sp_j(B(i\mapsto x_i)), Sp_{j,a_j}f)  & \text{if } k>j
\end{cases}.
\end{align*}

However, this time $Sp_j(B(i\mapsto x_i))= (Sp_jB)(i-1\mapsto x_i)$. We evaluate to
\[
 (Sp_{j,a_j}f)_{i-1}\big(\args{Sp_{j,a_j}f}(i-1,x_i,Sp_jB)\big).
\]
We observe that the $\mu x_i$ in front actually corresponds to the $(i-1)$-th coordinate of the input vector of $Sp_{j,a_j}f$. 
Hence we get precisely
\[\nested(n-1,i-1,Sp_jB,Sp_{j,a_j}f)\]
which is RHS.
\end{proofEnd}

\subsubsection{Unraveling towards Inequality}
\label{subsec:ai_geq_ai'}
Recall that our task is to show $a_i = a_i'$. We illustrate $a_i\geq a_i'$ by considering~$n=3$ and $i=1$. We have
\begin{align*}
    a_1 &= f_1(a_1,a_2,a_3) \\
        &= f_1(a_1,f_2(a_1,a_2,a_3), f_3(a_1,a_2,a_3)) \\
        &= f_1(a_1,f_2(a_1,a_2,f_3(a_1,a_2,a_3)), f_3(a_1,f_2(a_1,a_2,a_3),a_3)).
\end{align*}
By monotonicity of $f_1,f_2,f_3$, we are able to get
\begin{equation}
  \begin{aligned}
    a_1 \geq f_1(a_1,\mu x_2.f_2(a_1,x_2,\mu x_3.f_3(a_1,x_2,x_3)), \\
    \mu x_3.f_3(a_1,\mu x_2.f_2(a_1,x_2,x_3),x_3)).
  \end{aligned}
  \label{eqn:unfold-fold}
\end{equation}
Looking at \cref{eqn:unfold-fold} carefully, we are able to generalize it using $\nested$, as follows.

\begin{theoremEnd}{lemma}[\path{general_Bekic_claim}]
    \label[lem]{lem:nested_ineq}
    Let $(a_1,\dots,a_n)$ be a fixpoint of $f$. Then 
    \begin{equation}
        \label{eqn:nested_ineq}
        a_i\geq f_i\big(\args{f}(i,a_i,B_\bot)\big).
    \end{equation}
\end{theoremEnd}

\begin{proofEnd}
    By induction on $n$. Let $n=1$. Then $f:L\rightarrow L$ has least fixpoint $a_1=\mu x . f(x)$. Then $a_1=f(a_1)$.

    Suppose $n>1$. We fix a general $i$ such that $1<i<n$. The cases $i=1$ and $i=n$ are simplifications of the general case. First for each $j\neq i$, observe that $a_j$ is part of a vectorial fixpoint for $f$ specialized on $a_i$:
    \[Sp_{i,a_i}f(a_1,\dots,\widehat{a_i},\dots,a_n)=(a_1,\dots,\widehat{a_i},\dots,a_n).\] 

    The above input and output vectors are of length $n-1$, and $Sp_{i,a_i} f$ is obviously monotone. Note that when $j>i$, $a_j$ is at the $(j-1)$-th coordinate of $Sp_{i,a_i}f$. By the induction hypothesis, we have for each $j\neq i$
    \begin{align*}
    & a_j \geq \\
    &     \begin{cases}
        (Sp_{i,a_i} f)_j\big(\args{Sp_{i,a_i}f}(j,a_j,B_\bot)\big)
        & \text{if } j<i \\
        (Sp_{i,a_i} f)_{j-1}\big(\args{Sp_{i,a_i}f}(j-1,a_j,B_\bot)\big)
        & \text{if } j>i
    \end{cases}.
    \end{align*}
    When $j<i$, we have by \cref{lem:shift}
    \begin{align*}
    & \nested(n-1,k,[j\mapsto a_j],Sp_{i,a_i}f) = \\
    & \begin{cases}
        \nested(n,k,[j\mapsto a_j, i\mapsto a_i],f) & \text{if } k<i \\
        \nested(n,k+1, [j\mapsto a_j, i\mapsto a_i],f) & \text{if } k+1>i
    \end{cases}.
    \end{align*}
    
    When $j>i$, we have again by \cref{lem:shift}
    \begin{align*}
    & \nested(n-1,k,[j-1\mapsto a_j],Sp_{i,a_i}f) = \\
    & \begin{cases}
        \nested(n,k,[j\mapsto a_j, i\mapsto a_i],f) & \text{if } k<i \\
        \nested(n,k+1, [j\mapsto a_j, i\mapsto a_i],f) & \text{if } k+1>i
    \end{cases}.
    \end{align*}

Let us fix some $j>i$. Then
\begin{align*}
    & 
    \begin{alignedat}{3}
      a_j
    \end{alignedat} \\
    & 
    \begin{alignedat}{3}
    \geq & (Sp_{i,a_i}f)_{j-1}\big(\args{Sp_{i,a_i}f}(j-1,a_j,B_\bot)\big)
    \end{alignedat} \\
    & 
    \begin{alignedat}{3}
      = & f_j\big(\args{f}(j,a_j,[i\mapsto a_i])\big).
    \end{alignedat}
\end{align*}
By definition of least fixpoint we get
\begin{align*}
        a_j &\geq \mu {x_j}. f_j\big(\args{f}(j,x_j,[i\mapsto a_i])\big) \\
        &= \nested(n,j,[i\mapsto a_i],f).
\end{align*}

Now fix some $j<i$. Then we have similarly
\begin{align*}
        a_j & \geq (Sp_{i,a_i}f)_{j}\big(\args{Sp_{i,a_i}f}(j,a_j,B_\bot)\big) \\
    & = f_j\big(\args{f}(j,a_j,[i\mapsto a_i])\big)
\end{align*}

and we get the same inequality
\begin{equation*}
    a_j\geq \nested(n,j,[i\mapsto a_i],f).
\end{equation*}

We substitute this inequality into the equation
\[a_i = f_i(a_1,\dots,a_n)\]
and we get
\begin{equation*}
        a_i \geq f_i\big(\args{f}(i,a_i,B_\bot)\big)
\end{equation*}
which is exactly what is claimed.
\end{proofEnd}

From \cref{lem:nested_ineq}, we have
\begin{align*}
    a_i &\geq \mu x_i. f_i(\lambda j. ?j=i:x_i; \nested(n,j,B_\bot (i\mapsto x_i),f)) \\
    & = \nested(n,i,B_\bot,f) = a_i' \label{eqn:ai_ge_ai'}.
\end{align*}

\subsubsection{The Reverse Inequality}
To prove $a_i\leq a_i'$, we construct a fixpoint of $f$ with $a_i'$ at the $i$-th coordinate. 
First we specialize $f$ with $i$-th slot to $a_i'$. 
Recall that $E_{i,a_i}(y_1,\dots,y_{n-1})$ is the~$n$-ary vector formed by adding $a_i$ to the $i$-th position of $(y_1,\dots,y_{n-1})$. 
Define $a_k''$ as follows:

\begin{equation}
    \label{eqn:ak''}
a_k'' \equiv \begin{cases}
    \nested(n,k,B_\bot(i\mapsto a_i'),f) & k<i \\
    \nested(n,k+1,B_\bot(i\mapsto a_i'),f) & n\geq k\geq i.
\end{cases}
\end{equation}

We claim $E_{i,a_i'}(a_1'',\dots,a_{n-1}'')$ satisfies the requirement.

\begin{theoremEnd}{lemma}[\path{new_fp}]
    \label[lem]{lem:ai_le_ai'}
    $E_{i,a_i'}(a_1'',\dots,a_{n-1}'')$ is a fixpoint of $f$.
\end{theoremEnd}

\begin{proofEnd}
  Recall the definition of $a_k''$:
  \begin{equation*}
a_k'' \equiv \begin{cases}
    \nested(n,k,B_\bot(i\mapsto a_i'),f) & k<i \\
    \nested(n,k+1,B_\bot(i\mapsto a_i'),f) & n\geq k\geq i
\end{cases}.
\end{equation*}
   It suffices to show that
    \begin{equation}
      \label{eq:first}
      f_i(E_{i,a_i'}(a_1'',\dots,a_{n-1}'')) = a_i'
    \end{equation}
    and 
    \begin{equation}
      \label{eq:snd}
        f_h(E_{i,a_i'}(a_1'',\dots,a_{n-1}'')) = \begin{cases}
            a_h'' & h<i \\
            a_{h-1}'' & h> i
        \end{cases}.
    \end{equation} 
    We first show \cref{eq:snd}. Expand the definition of $Sp_{i,a_i}f$, where $Sp_{i,a_i}f$ appears first in the \textit{Notation} at the beginning of \cref{sub:general_Bekic_proof}.
\begin{equation}
    \label{eqn:sp}
    \begin{aligned}
     Sp_{i,a_i}f(\vec{y}) = (f_1(E_{i,a_i}(\vec{y})),\dots,f_{i-1}(E_{i,a_i}(\vec{y})), \dots,\\
     f_{i+1}(E_{i,a_i}(\vec{y})), \dots, f_n(E_{i,a_i}(\vec{y})))         
    \end{aligned}
\end{equation}
$Sp_{i,a_i}f$ is monotone on $L_1\times\dots L_{i-1}\times L_{i+1}\times\dots\times L_n$. Applying the induction hypothesis to $Sp_{i,a_i'}f$, we have
\begin{equation}
    \label{eqn:general_Bekic_IH}
\begin{aligned}
    & \mu \begin{bmatrix}
    y_1 \\ \dots \\ y_{n-1}
\end{bmatrix}. \begin{bmatrix}
    (Sp_{i,a_i'}f)_1(\vec{y}) \\ \dots \\ (Sp_{i,a_i'}f)_{n-1}(\vec{y})
\end{bmatrix} \\
  = & \begin{bmatrix}
    \nested(n-1,1,B_\bot,Sp_{i,a_i'}f) \\ \dots \\ \nested(n-1,n-1,B_\bot,Sp_{i,a_i'}f)
\end{bmatrix}
\end{aligned}.
\end{equation}

By \cref{lem:shift}, we have 
\[\nested(n,k,B(i\mapsto a_i'), f) = \nested(n-1,k,Sp_iB,Sp_{i,a_i'}f)\] when $1\leq k<i$. 
When $n-1\geq k\geq i$, 
we have that $k+1>i$ so again by \cref{lem:shift} we have $\nested(n,k+1,B(i\mapsto a_i'), f) = \nested(n-1,k,Sp_iB,Sp_{i,a_i'}f)$ when $k<i$.
 Rewrite RHS of \cref{eqn:general_Bekic_IH} to get
\begin{equation}
    \label{eqn:IH'}
    \begin{aligned}
    & \mu \begin{bmatrix}
    y_1 \\ \dots \\  y_{i-1}\\y_i \\ \dots \\ y_{n-1}
\end{bmatrix}. \begin{bmatrix}
    (Sp_{i,a_i'}f)_1(\vec{y}) \\ \dots \\ (Sp_{i,a_i'}f)_{i-1}(\vec{y}) \\ (Sp_{i,a_i'}f)_{i}(\vec{y}) \\ \dots \\ (Sp_{i,a_i'}f)_{n-1}(\vec{y})
\end{bmatrix} \\ 
  = & \begin{bmatrix}
    \nested(n,1,B_\bot(i\mapsto a_i'),f) \\ \dots \\ \nested(n,i-1,B_\bot(i\mapsto a_i'), f) \\ \nested(n,i+1,B_\bot(i\mapsto a_i'), f) \\ \dots \\  \nested(n,n,B_\bot(i\mapsto a_i'),f)
\end{bmatrix}    
    \end{aligned}
\end{equation}

    \cref{eq:snd} follows readily from \cref{eqn:IH'}, recalling that $Sp_{i,a_i'}f(\vec y) = \pi_{1,\dots,i-1,i+1,\dots,n} \circ f (E_{i,a_i'}(\vec y))$.
    
    To see \cref{eq:first}, note that 
    \begin{align*}
        a_i' &= \nested(n,i,B_\bot,f) \\
                          &= \mu x_i. f_i\big(E_{i,x_i}(a_1'',\dots,a_{n-1}'')\big).
    \end{align*}
    Hence, we have $a_i' = f_i(E_{i,a_i'}(a_1'',\dots,a_{n-1}''))$ from the last equality. This finishes the proof.
\end{proofEnd}

Note that the $i$-th coordinate of $E_{i,a_i'}(a_1'',\dots,a_{n-1}'')$ is exactly $a_i'$. 
Hence $a_i\leq a_i'$ by \cref{lem:ai_le_ai'} and definition of LFP. Combined with the argument in \cref{subsec:ai_geq_ai'}, we have proven \cref{thm:general_bekic}.

The Isabelle code for this section closely follows the proofs in the 
\appendixref{app:all}.
The heaviest workload is on vector comparisons by case distinction on coordinate ranges.

\subsection{Proof of Syntactic Beki\v{c}}
\label{sub:syn_Bekic}
To show $\itersub$ interprets to $\nested$, we first give a name for the operator F in \cref{eqn:sem_subst_op}, parameterized over input variables and \rlGL{} games.

\begin{definition}[\path{nary_subst_op}]
Let $x_1,\dots,x_n$ be variables and $\alpha_1,\dots,\alpha_n$ be \rlGL{} games. Fix a neighborhood structure $\N$ and valuation $I$. Then
\begin{multline*}
nary\_subst\_op(\N,I,\vec{x},\vec{\alpha})(w_1,\dots,w_n) \coloneq \\
\big(\N\ddl\alpha_1\ddr^{I[\vec{x}\mapsto \vec{w}]},\dots,\N\ddl\alpha_n\ddr^{I[\vec{x}\mapsto \vec{w}]}\big).
\end{multline*}
\end{definition}

We claim in the following theorem that \texttt{iter\_sub} gives precisely the $\beta_i$ we need in \cref{thm:syn_Bekic}.
For a partial map $B$ with $D=\dom B$, 
we write $I[x_k\mapsto B(k)]_{k\in D}$ for the valuation that agrees with $I$ except that it sends each $x_k$ with $k\in D$ to $B(k)$.

\begin{theorem}[Syntactic and Semantic Fixpoint Compatible, \path{nested__iter_sub}]
\label{thm:nested__iter_sub}
Fix a neighborhood structure~$\N$ and valuation $I$. Let $n\in \mathbb N$, $i\in\{1..n\}$, $x_1,\dots,x_n$ be variables, $\alpha_1,\dots,\alpha_n$ be \rlGL{} games, $B$ be a partial map with domain~$\{1..n\}$ and codomain $\W(|\N|)$. Suppose $i\notin \dom B$. 
Then
\begin{multline*}
    \nested (n,i,B,nary\_subst\_op(\N,I,\vec{x},\vec{\alpha})) \\
 = \N \ddl \itersub (i,\vec{x},\vec{\alpha},\{1..n\}\setminus D)\ddr^{I[x_k\mapsto B(k)]_{k\in D}}.
\end{multline*}
\end{theorem}

\begin{proof}[Proof sketch]
By induction on the cardinality of $\{1..n\}\setminus D$. This number decreases over the recursive calls.
If $\{1..n\}\setminus D = \emptyset$, then $B$ is defined for each coordinate. In particular, $i\in D$, 
which is a contradiction.
If $\{1..n\}\setminus D$ is non-empty, the inductive case demonstrates that the unfoldings of $\nested$ and $\itersub$ are in sync.
We give its full proof in \appendixref{app:bekic_proofs}.
\end{proof}

\begin{proof}[Proof of \cref{thm:syn_Bekic}]
Using \cref{thm:general_bekic} with $f=\ $\path{nary_subst_op} and \cref{thm:nested__iter_sub} with $B=B_\bot$, we get
\begin{equation*}
    \mu \begin{bmatrix}
    w_1 \\ w_2 \\ \dots  \\ w_n
\end{bmatrix}. \begin{bmatrix}
    \N\ddl\alpha_1\ddr^{I[\vec{x}\mapsto \vec{w}]} \\ \N\ddl\alpha_2\ddr^{I[\vec{x}\mapsto \vec{w}]} \\
    \dots \\
    \N\ddl\alpha_n\ddr^{I[\vec{x}\mapsto \vec{w}]}
\end{bmatrix} = \begin{bmatrix}
    \N\ddl \itersub (1, \vec{x}, \vec{\alpha}, \{1..n\})\ddr^{I} \\ 
    \N\ddl \itersub (2, \vec{x}, \vec{\alpha}, \{1..n\})\ddr^{I} \\
    \dots \\
    \N\ddl \itersub (n, \vec{x}, \vec{\alpha}, \{1..n\})\ddr^{I}
\end{bmatrix}.
\end{equation*}
which shows that $\itersub (i, \vec{x}, \vec{\alpha}, \{1..n\})$ is a sufficient $\beta_i$ satisfying \cref{thm:syn_Bekic}.
\end{proof}
Correspondingly in Isabelle code, the step that uses \cref{thm:general_bekic} is
\begin{isabelle}
\isakeywordONE{from}\isamarkupfalse%
\ general{\isacharunderscore}{\kern0pt}Bekic{\isacharbrackleft}{\kern0pt}OF\ b{\isadigit{1}}\ b{\isadigit{2}}\ b{\isadigit{3}}{\isacharbrackright}{\kern0pt}\isanewline
\isakeywordONE{have}\isamarkupfalse%
\ {\isachardoublequoteopen}LFP\isactrlbsub {\isasymOtimes}Sem\ N\ Suc\ m\isactrlesub \ {\isacharparenleft}{\kern0pt}restrict\ {\isacharparenleft}{\kern0pt}nary{\isacharunderscore}{\kern0pt}subst{\isacharunderscore}{\kern0pt}op\ N\ I\ {\isacharparenleft}{\kern0pt}Suc\ m{\isacharparenright}{\kern0pt}\ xs\ {\isasymalpha}{\isacharparenright}{\kern0pt}\ {\isacharparenleft}{\kern0pt}carrier\ {\isasymOtimes}Sem\ N\ Suc\ m{\isacharparenright}{\kern0pt}{\isacharparenright}{\kern0pt}\ {\isacharequal}{\kern0pt}\isanewline
{\isacharparenleft}{\kern0pt}{\isasymlambda}i{\isasymin}{\isacharbraceleft}{\kern0pt}{\isadigit{1}}{\isachardot}{\kern0pt}{\isachardot}{\kern0pt}Suc\ m{\kern0pt}{\isacharbraceright}{\kern0pt}{\isachardot}{\kern0pt}\ nested\ {\isacharparenleft}{\kern0pt}Sem\ N\ Suc\ m{\isacharparenright}{\kern0pt}\ i\ Bot\ {\isacharparenleft}{\kern0pt}restrict\ {\isacharparenleft}{\kern0pt}nary{\isacharunderscore}{\kern0pt}subst{\isacharunderscore}{\kern0pt}op\ N\ I\ {\isacharparenleft}{\kern0pt}Suc\ m{\isacharparenright}{\kern0pt}\ xs\ {\isasymalpha}{\isacharparenright}{\kern0pt}\ {\isacharparenleft}{\kern0pt}carrier\ {\isasymOtimes}Sem\ N\ Suc\ m{\isacharparenright}{\kern0pt}{\isacharparenright}{\kern0pt}{\isacharparenright}{\kern0pt}{\isachardoublequoteclose}
\end{isabelle}

The LHS is LFP of \path{nary_subst_op}, and RHS is $\nested$. 
The expression $Sem\ N\ Suc\ m$ is shorthand for the $(m+1)$-ary product of $\W(|\N|)$.

At this point, we have a concrete witness to the existential claim in \cref{thm:syn_Bekic}: 
The explicit, per-coordinate expression for a vectorial semantic fixpoint operator (\path{nary_subst_op}) is given by $\itersub$, the iterated substitution on games.

\section{Related Work}
\label{sec:discussion}

Prior formlizations in Isabelle/HOL cover differential game logic (\dGL{})~\cite{dGLpaper,Differential_Game_Logic-AFP}
and differential dynamic logic \dL{}~\cite{dLformalpaper,Differential_Dynamic_Logic-AFP}. 
Unlike our formalization whose purpose is to confirm correctness of metatheory and translations,
the formalizations of \dL{} and \dGL{} mechanize soundness of the proof calculus and uniform substitution
as implemented in the KeYmaera~X theorem prover~\cite{KeYX}.
As a key difference, we use \textbf{locale}s to leave the semantics abstract,
whereas the formalizations of \dL{} and \dGL{} fix concrete semantics for their particular application.

Remarkable similarities between our and \dL{} and \dGL{} formalizations are as follows:
(1) Our work and prior work heavily emphasize substitution, either through uniform substitution or iterated substitution;\ 
(2) All works use inductive predicates to identify fragments of logics.
This suggests future work that explores abstract approaches to syntax, 
to abstract from substitution routines.
There are Isabelle libraries \cite{nominalpaper,Nominal2-AFP} that treat names and bindings as first-order objects,
and could provide useful substitution rules for free \cite{Brugge2025}.
However, instantiating these libraries would cut down formalization cost significantly,
but may not be the most direct approach to formalizing syntax.

A library by Blanchette et al.\ provides an abstract soundness and completeness framework for FOL \cite{Blanchette2017}, with instantiation in the verifier SeCaV \cite{From2023,From2024}.
It is interesting to consider if this library can be ported to game logics, 
although a general completeness theory for \Lmu{} \cite{walukiewicz2000} has not been formalized yet,
which would be necessary for instantiation.
Rocq has a formalization of quantified modal logic \cite{borges2022} including its Kripke semantics and proof calculus.
It also has a significant development for FOL \cite{kirst2022coq} with a broad range of results from model theory to computability.
A Lean project formalizes a broad range of results in classical logic \cite{formalizedformallogic2024} with proof calculi represented as types.
This work provides alternative paths to formalize proof calculi for \GLs{} and \Lmu{}.

\section{Conclusion and Future Work}
\label{sec:conc}
This paper formalizes correctness of an embedding of \GLs{} into the modal $\mu$-calculus
through a chain of semantics-preserving translations.
For this purpose, 
we provide a first formalization of game logic with sabotage (GLs)
and a family of fixpoint logics including \Lmu{}, \RGL{}, \FLC{}, and \rlGL{}. 
Further, a general Beki\v{c} Theorem is given an explicit formulation and formalized.
The resulting Isabelle/HOL theories are medium-scale with \textasciitilde 25000 lines of code.
Natural future work includes a formalization of the translation from \Lmu{} to GLs and their axiomatizations.

\begin{acks}
  This project was funded in part by an Alexander von Humboldt Professorship
  and by a Postgraduate Studentship 
  of the Chinese University of Hong Kong.
\end{acks}

\bibliographystyle{ACM-Reference-Format}
\bibliography{sample-base}

\iflong
\appendix
\label[app]{app:all}
\section{Proofs of \texorpdfstring{\cref{sec:Bekic}}{}}
\label[app]{app:bekic_proofs}
For the proofs in this section, given a list of items $A_1,\dots,A_n$, let $A_1,\dots,\widehat{A_i}, \dots,A_n$ denote the remaining list with the $i$-th item deleted.
\printProofs

\else
\fi
\end{document}